\pdfoutput=1
\documentclass[letterpaper]{article} %
\usepackage{aaai2027}  %
\usepackage[hyphens]{url}  %
\usepackage{graphicx} %
\usepackage{natbib}  %
\usepackage{caption} %
\usepackage{algorithm}
\usepackage[noend]{algpseudocode}

\usepackage{newfloat}
\usepackage{listings}
\DeclareCaptionStyle{ruled}{labelfont=normalfont,labelsep=colon,strut=off} %
\floatstyle{ruled}
\newfloat{listing}{tb}{lst}{}
\floatname{listing}{Listing}

\usepackage{booktabs}

\usepackage{amsmath}
\usepackage{amssymb}
\usepackage{multirow}
\usepackage[table]{xcolor}

\definecolor{pibtpc}{HTML}{00806B}
\definecolor{lacampc}{HTML}{0B5FD9}
\definecolor{lacamstarpc}{HTML}{D6006E}

\newcommand{\pibtmod}[1]{\textbf{\textcolor{pibtpc}{#1}}}

\algnewcommand{\Input}{\item[\textbf{Input}]}
\algnewcommand{\Output}{\item[\textbf{Output}]}

\title{A Scalable Configuration-Search Framework for Multi-Agent Path Finding with Precedence Constraints}
\author{
    Viraj Parimi,
    Brian C. Williams
}
\affiliations{
    Massachusetts Institute of Technology\\
    \{vparimi, williams\}@mit.edu
}

\usepackage{tikz}
\usepackage{amsthm}
\usepackage{tabularx}
\usetikzlibrary{arrows.meta,positioning,calc,fit}
\newcommand{\pcmod}[1]{\textcolor{lacampc}{#1}}
\newcommand{\starmod}[1]{\textcolor{lacamstarpc}{#1}}
\newtheorem{lemma}{Lemma}
\newtheorem{theorem}{Theorem}

\newtheorem{proposition}{Proposition}

\begin{document}

\maketitle

\begin{abstract}
Multi-Agent Path Finding with Precedence Constraints (MAPF-PC) requires agents to visit ordered goal sequences while satisfying arbitrary acyclic dependencies among goals. Existing MAPF-PC solvers coordinate complete single-agent paths with CBS-PC providing completeness and optimality but demonstrated only at the scale of dozens of agents, while PBS-PC reaches hundreds by sacrificing both guarantees. Scalable MAPF methods based on priority inheritance and lazy configuration search do not transfer directly to MAPF-PC because active goals depend on task progress, and an agent blocked by precedence constraints may be unable to resolve the blockage itself. We extend these paradigms to MAPF-PC by augmenting joint configurations with task progress and introducing precedence donation, which propagates priority through the dependency graph to agents that own the blocking goals. Building on this mechanism, we introduce three planners. PIBT-PC is a fast online solver that constructs one joint move at a time but is incomplete. LaCAM-PC embeds PIBT-PC within lazy configuration search to revisit earlier coordination decisions, achieving completeness. LaCAM\textsuperscript{*}-PC further retains and rewires the explored configuration graph, providing anytime improvement and eventual optimality. We also release a benchmark of over 5,000 fixed-assignment instances spanning fourteen maps, varying goal-sequence lengths and precedence structures. Our methods solve up to 91.7\% of the 5,020 standard instances, compared with 2.6\% and 24.0\% for CBS-PC and PBS-PC respectively, and the LaCAM variants remain within 3\% of their sum of loss on jointly solved instances. They can also scale to instances with up to 6,000 agents and 12,000 goals, more than an order of magnitude beyond the previously reported MAPF-PC frontier.
\end{abstract}

\begin{links}
    \link{Code}{https://github.com/virajparimi/scalable-mapf-pc}
    \link{Website}{https://scalable-mapf-pc-mers.csail.mit.edu}
\end{links}

\section{Introduction}

Multi-Agent Path Finding (MAPF) asks a set of agents to reach their individual goals without colliding while moving through a shared environment~\cite{mapf_benchmarks}. It is a fundamental model for coordinating robot fleets in applications such as automated warehouses~\cite{warehouse_automation, li2021rhcr}, navigation~\cite{feng2025safe, parimi2026risk}, and multi-robot motion planning~\cite{shaoul2025mmd, parimi2025diffusion}. Classical MAPF, however, gives each agent a single goal and does not model dependencies between the tasks performed by different agents~\cite{mapf-pc-zhang}. For example, a component may need to be delivered before another robot installs it~\cite{mapf-pc-subtask, kedia2022optimalmultiagentpathfinding} or several subassemblies may need to be completed before final assembly begins~\cite{brown-task-path-stanford}. Such dependencies can form arbitrary acyclic structures over the team's goals.

\begin{figure}[t]
  \centering
  \includegraphics[width=\linewidth]{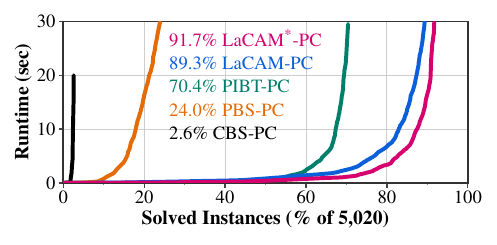}
  \caption{Performance on the MAPF-PC benchmark. Curves show the cumulative percentage of 5,020 instances solved within 30 seconds across twelve four-connected grid maps. Endpoint labels give final success rates. For LaCAM\textsuperscript{*}-PC, runtime is measured to the first solution.}
  \label{fig:overall_result}
\end{figure}

Multi-Agent Path Finding with Precedence Constraints (MAPF-PC) captures this setting by equipping each agent with a given ordered goal sequence and imposing precedence constraints between goals of different agents~\cite{mapf-pc-zhang}. A solution must coordinate both physical motion and the order in which goals are completed. Prior work on MAPF-PC introduced CBS-PC and PBS-PC, which extend Conflict-Based Search (CBS)~\cite{sharon-cbs} and Priority-Based Search (PBS)~\cite{PBS}, respectively. CBS-PC is complete and optimal, and was demonstrated at the scale of dozens of agents, while PBS-PC relaxes both guarantees and was shown to reach hundreds of agents and approximately one thousand goals. These methods work well at moderate scale, but full single-agent path search becomes expensive as agents, goals, and precedences grow.

Classical MAPF has addressed a similar cost by shifting from path-based coordination toward fast generation and search over joint configurations. Priority Inheritance with Backtracking (PIBT) constructs one joint move at a time with very low planning overhead~\cite{Okumura_2022}. Lazy Constraints Addition Search for MAPF (LaCAM) uses such a generator in a lazy search that systematically recovers alternative joint moves, achieving completeness~\cite{okumura2022lacamsearchbasedalgorithmquick}, and LaCAM\textsuperscript{*} rewires the explored configuration graph for anytime improvement~\cite{okumura2023improvinglacamscalableeventually}. Together, these developments have scaled classical MAPF from hundreds of agents to ten thousand agents.

The same ideas do not transfer directly to MAPF-PC as the same agent positions can correspond to different active goals and legal transitions depending on which goals have already been completed. Task progress must therefore be represented explicitly as part of the search state. Precedence constraints introduce additional difficulty for priority-based coordination. When an agent is blocked by another agent occupying its desired location, spatial priority inheritance can transfer urgency to the agent that must move. When an agent is blocked by an incomplete predecessor event, however, the blockage may need to be resolved by an agent elsewhere in the environment. The agent experiencing the delay is generally not the agent that can remove it. A scalable MAPF-PC solver must therefore account for both spatial interference and responsibility for completing predecessor events.

We extend the scalable planning principles of PIBT and LaCAM to MAPF-PC with the following contributions:
\begin{itemize}
    \item \emph{Precedence donation}, which extends priority inheritance from spatial blocking to precedence blocking by propagating the priority of an agent blocked by an incomplete predecessor event to the agent that owns it.
    \item Three planners that reuse the one-step generator of PIBT, the lazy search of LaCAM and the rewiring of LaCAM\textsuperscript{*}.
    PIBT-PC is a fast but incomplete online solver built on precedence donation.
    LaCAM-PC embeds it in lazy search over configurations augmented with task progress and is complete.
    LaCAM\textsuperscript{*}-PC adds an admissible temporal bound and is anytime and eventually optimal.
    \item A benchmark of over 5,000 fixed-assignment instances spanning diverse maps, agent loads, goal-sequence depths and precedence structures.
\end{itemize}
LaCAM\textsuperscript{*}-PC solves 91.7\% of the 5,020 standard instances within 30 seconds (Figure~\ref{fig:overall_result}), compared to 2.6\% for CBS-PC and 24.0\% for PBS-PC, and our methods scale to warehouse instances with 6,000 agents and 12,000 goals.

\section{Related Work}
\label{sec:related-work}
\paragraph{Multi-goal and task-level MAPF.}
Multi-goal MAPF plans visits to a set of locations whose order is chosen by a planner~\cite{surynek2021multigoal, zhong2022mgtapf}, while lifelong MAPF and multi-agent pickup and delivery repeatedly assign tasks during execution~\cite{sven-mapd-2017,Liu2019}. Task-assignment and path-finding formulations additionally optimize which agent performs a task, jointly with routing under precedence~\cite{brown-task-path-stanford}, temporal constraints~\cite{chong2024optimaltaskassignmentpath}, or large neighborhood search over reassignments~\cite{shaw1997lns, parimi2026largeneighborhoodsearchmultiagent}. These problems couple task allocation with path planning, whereas MAPF-PC fixes agent-goal assignments and coordinates motion under task precedences.
\paragraph{Precedence-constrained MAPF.}
\citet{kedia2022optimalmultiagentpathfinding} introduce a CBS-based makespan-optimal solver for precedence-constrained planning tasks. \citet{mapf-pc-zhang} model ordered goal sequences with arbitrary precedence constraints, and introduce two adaptations that search over full single-agent paths. CBS-PC extends CBS by resolving collision and precedence conflicts, and propagating goal-completion bounds through a Simple Temporal Network (STN)~\cite{dechter-stn}. PBS-PC extends PBS by ordering agents and replanning lower-priority agents, giving a faster but incomplete, suboptimal alternative.
\paragraph{Scalable configuration-based MAPF.}
Scalability in classical MAPF has been pursued through bounded-suboptimal and anytime path search~\cite{barer2014ecbs,li2022mapf-lns2}, and by generating and searching over joint configurations. PIBT constructs one joint move at a time using priority inheritance and backtracking, with low overhead but no completeness guarantee~\cite{Okumura_2022}. LaCAM embeds such fast generation within a persistent constraint tree that lazily enumerates alternatives, recovering completeness at scale~\cite{okumura2022lacamsearchbasedalgorithmquick}. LaCAM\textsuperscript{*} further rewires the explored graph for anytime improvement and eventual optimality~\cite{okumura2023improvinglacamscalableeventually}. Subsequent work improves configuration generation through engineered or learned guidance~\cite{okumura2024engineeringlacamastrealtimelargescale, shen2026lightweighttrafficmapefficient}, extends the lazy search to real-time planning with per-iteration time budgets~\cite{Liang_2025}, and generalizes priority inheritance to multiple simultaneous spatial dependencies between agents~\cite{jiang2026planningmapfagentdependencies}. These generalizations remain within classical MAPF. We instead adapt the configuration-search paradigm to ordered goals and inter-agent precedence constraints, where an agent may be blocked by another agent's unfinished work.

\section{Problem Formulation}
\label{sec:problem}
\paragraph{Instance.}
Let $G = (V, E)$ be a connected undirected graph, where vertices are locations and edges are available moves. A MAPF-PC instance consists of agents $\mathcal{A} = \{1, \ldots, n\}$. Each agent $i \in \mathcal{A}$ has a start vertex $s_i \in V$ and is given an ordered goal sequence $\mathbf{g}_i = \langle g_i^1, \ldots, g_i^{m_i} \rangle$, where $m_i \geq 1$ and goal $g_i^j$ has location $\operatorname{loc}(g_i^j) \in V$. Start vertices are pairwise distinct, as are the final goal locations.
\paragraph{Configurations and motion.}
A configuration $Q = (q_1, \ldots, q_n) \in V^n$ specifies all agent locations and $\mathcal{N}(v) = \{u \in V \mid (v,u) \in E\}$ denotes the neighbors of $v \in V$. At every discrete timestep, a transition from $Q$ to $Q'=(q_1', \ldots, q_n')$ is valid if $q_i' \in \{q_i\} \cup \mathcal{N}(q_i)$ for all $i \in \mathcal{A}$, and it contains neither a vertex conflict nor an edge conflict. For distinct agents $i$ and $j$, a vertex conflict occurs if $q_i' = q_j'$, and an edge conflict if $q_i = q_j'$ and $q_j = q_i'$. A joint path is a finite sequence $\Pi = \langle Q^0, \ldots, Q^H \rangle$, where $Q^0 = (s_1, \ldots, s_n)$, $q_i^t$ is agent $i$'s location in $Q^t$, and every transition is valid.
\paragraph{Goal events and precedence.}
Each goal $g_i^j$ induces an event $e_i^j$ owned by agent $i$ with $\operatorname{loc}(e_i^j) = \operatorname{loc}(g_i^j)$. Let $\mathcal{E} = \{e_i^j \mid i \in \mathcal{A},\ 1 \leq j \leq m_i\}$ denote all goal events. Their ordering is represented by a directed graph $\mathcal{G}^{\mathrm{eve}} = (\mathcal{E},\mathcal{P})$ where $\mathcal{P} = \mathcal{P}_{\mathrm{seq}} \cup \mathcal{P}_{\mathrm{ext}}$. Here, $\mathcal{P}_{\mathrm{seq}} = \{(e_i^j, e_i^{j+1}) \mid i \in \mathcal{A},\ 1 \leq j < m_i\}$ encodes each agent's goal sequence, and $\mathcal{P}_{\mathrm{ext}} \subseteq \mathcal E \times \mathcal E$ contains the inter-agent precedence constraints, which may relate any pair of events. An edge $(e, e') \in \mathcal{P}$ requires $e$ to be completed before $e'$. We assume $\mathcal{G}^{\mathrm{eve}}$ is acyclic, and define $\operatorname{pred}(e) = \{e' \in \mathcal{E} \mid (e', e) \in \mathcal{P}\}$.
\paragraph{Event completion and solution.}
For $\Pi=\langle Q^0,\ldots,Q^H\rangle$, the completion time of event $e_i^j$ is
\[
\begin{aligned}
    \tau_\Pi(e_i^j) = \min\{ t \in \{0, \ldots, H\} \mid {} &
    q_i^t = \operatorname{loc}(e_i^j), \\[-1mm]             &
    \tau_\Pi(e) < t \ \forall e \in \operatorname{pred}(e_i^j)\}
\end{aligned}
\]
with $\tau_\Pi(e_i^j) = \infty$ if the set is empty. This is well defined as $\mathcal G^{\mathrm{eve}}$ is acyclic, so completion times are determined by induction in topological order, with the predecessor condition holding vacuously for events with no predecessors. Thus, an event completes at the first timestep when its agent is at the corresponding location and all of its predecessors have completed strictly earlier. A solution satisfies $\tau_\Pi(e) < \infty$ for every $e \in \mathcal{E}$ and terminates with $Q^H = \bigl(\operatorname{loc}(e_1^{m_1}), \ldots, \operatorname{loc}(e_n^{m_n})\bigr)$.
\paragraph{Objective.}
Unlike prior MAPF-PC formulations that optimize sum of costs, we follow~\cite{stadley2010, WAGNER20151, okumura2023improvinglacamscalableeventually} and minimize sum of loss. It accumulates a fixed cost per transition and per agent, unlike sum of costs, making it compatible with search over joint configurations. On transition $Q^t\rightarrow Q^{t+1}$, agent $i$ incurs
\[
c_i^t(\Pi) = \begin{cases}
                0, &
                \tau_\Pi(e_i^{m_i}) \le t \ \land\
                q_i^t = q_i^{t+1} = \operatorname{loc}(e_i^{m_i}), \\
                1, & \text{otherwise}.
            \end{cases}
\]
The cost of a joint path $\Pi = \langle Q^0, \ldots, Q^H \rangle$ is $J(\Pi) = \sum_{t=0}^{H-1} \sum_{i \in \mathcal A} c_i^t(\Pi)$. An agent therefore stops accumulating cost once it has completed its final event and remains at its final goal. A MAPF-PC solver seeks to minimize $J(\Pi)$.

\section{Configuration Search for MAPF-PC}
\label{sec:method}

\subsection{Augmented Configurations}
\label{sec:augmented-configurations}

For a configuration $Q$, we define a progress vector
\[
    \mathbf{k} = (k_1, \ldots, k_n), \qquad k_i \in \{0, \ldots, m_i\},
\]
where $k_i$ is the length of the completed prefix of agent $i$'s goal sequence. The corresponding completed-event set is $\mathcal{C}(\mathbf{k}) = \{e_i^j \mid i \in \mathcal A,\ 1 \leq j \leq k_i\}$. If $k_i < m_i$, then $a_i(\mathbf{k}) = e_i^{k_i+1}$ is agent $i$'s \emph{active event}. It is \emph{enabled} when $\operatorname{pred}(a_i(\mathbf{k})) \subseteq \mathcal C(\mathbf{k})$. An augmented configuration is a state
\[
    X = (Q, \mathbf{k}).
\]
Given a valid motion $Q \rightarrow Q'$, the successor progress is determined by, for each $i$ with $k_i < m_i$,
\[
    k_i' =
        \begin{cases}
            k_i+1, &
            q_i' = \operatorname{loc}(a_i(\mathbf{k})) \text{ and }a_i(\mathbf{k}) \text{ is enabled}, \\
            k_i, &
            \text{otherwise},
        \end{cases}
\]
while completed agents keep $k_i' = m_i$. The initial state is $X^0=(Q^0, \mathbf{k}^0)$, where $\mathbf{k}^0$ is obtained by applying the completion rule once at $Q^0$. A state is a goal state if $k_i = m_i$ and $q_i = \operatorname{loc}(e_i^{m_i})\ \forall \, i \in \mathcal A$. Thus identical positions with different progress define distinct states.

\subsection{PIBT-PC}
\label{sec:pibt-pc}

PIBT constructs one collision-free joint move by processing agents in priority order and recursively displacing ones that occupy their preferred destinations~\cite{Okumura_2022}. In MAPF-PC, spatial priority alone is insufficient. An agent may be unable to complete its active event because an incomplete predecessor is owned by another agent, possibly far from the blocked one. PIBT-PC addresses this mismatch through \emph{precedence donation}, which transfers urgency from blocked agents to owners of their incomplete predecessors.
\paragraph{Precedence donation.}
At a state $X = (Q, \mathbf{k})$, PIBT-PC directs each unfinished agent toward its active event and each completed agent toward its final goal. We define
\[
    \gamma_i(X) =
                    \begin{cases}
                        \operatorname{loc}(a_i(\mathbf{k})), &
                        k_i < m_i, \\
                        \operatorname{loc}(e_i^{m_i}),       &
                        k_i = m_i.
                    \end{cases}
\]
For each unfinished agent, let $\mathcal{U}_i(X) = \operatorname{pred}(a_i(\mathbf{k})) \setminus \mathcal{C}(\mathbf{k})$ denote the incomplete predecessors of its active event. When $\mathcal{U}_i(X) \neq \emptyset$, agent $i$ donates its priority to the owners of these incomplete predecessors. Let $\operatorname{own}(e_i^j) = i$ denote the owner of an event, and let $p_i$ be the current PIBT priority of agent $i$. We define the \emph{precedence-donation graph} $\mathcal G_X^{\mathrm{don}} = \bigl(\mathcal A, \mathcal E_X^{\mathrm{don}}\bigr)$ where $\mathcal E_X^{\mathrm{don}} = \{(i, \operatorname{own}(e)) \mid k_i < m_i, \ e \in \mathcal U_i(X)\}$. An edge $(i, j) \in \mathcal E_X^{\mathrm{don}}$ indicates that agent $i$ is blocked by an incomplete predecessor owned by agent $j$ and donates its priority to $j$. Donation is propagated transitively by assigning
\[
\widehat p_i = \max\{p_j \mid j = i \text{ or } j \leadsto i \text{ in } \mathcal{G}^{\mathrm{don}}_X\},
\]
where the maximum uses the total order of the PIBT priority keys and $j \leadsto i$ denotes a directed path from $j$ to $i$ in $\mathcal G_X^{\mathrm{don}}$. Consequently, an agent inherits the maximum urgency of all agents that depend on its incomplete work. As $\mathcal{G}^{\mathrm{eve}}$ is acyclic, so is $\mathcal{G}^{\mathrm{don}}_X$. Each donation edge $(i, j)$ implies a path $a_j(\mathbf{k}) \leadsto a_i(\mathbf{k})$ in $\mathcal G^{\mathrm{eve}}$, since $j$'s active event precedes all of its incomplete events. A donation cycle would therefore close a cycle over active events contradicting acyclicity. Effective priorities can thus be propagated in topological order.
\paragraph{Spatial coordination.}
The effective priorities induce a motion order $\prec_X$. PIBT-PC processes agents in this order and applies the standard recursive PIBT procedure to construct a collision-free joint move toward the targets $\gamma_i(X)$. When effective priorities are equal, enabled agents precede blocked agents, followed by the standard PIBT tie-breaking rules. Candidate vertices are ordered by distance to $\gamma_i(X)$, and ties favor unoccupied vertices. PIBT-PC therefore modifies only the priority computation and candidate ordering, while the underlying spatial coordination remains unchanged.

\begin{algorithm}[t]
\caption{PIBT-PC. One joint move at an augmented configuration. MAPF-PC modifications are shown in \textcolor{pibtpc}{color}.}
\label{alg:pibt-pc}
\begin{algorithmic}[1]

\Input $X = (Q_{\mathrm{from}}, {\color{pibtpc}\mathbf{k}})$, agents $\mathcal A$, and base priorities $p$
\Output Successor $X' = (Q_{\mathrm{to}}, {\color{pibtpc}\mathbf{k}}')$, where $Q_{\mathrm{to}}[i] = \bot$ denotes an unassigned destination

\State \pibtmod{compute $\gamma_i(X)$ and $\mathcal U_i(X)$ for all $i \in \mathcal A$}
\State \pibtmod{construct $\mathcal G_X^{\mathrm{don}}$ and propagate $p$ to obtain $\widehat p$}
\State \pibtmod{order $\mathcal A$ by the precedence-aware motion order $\prec_X$}

\State \textbf{for each} $i \in \mathcal A$ \textbf{with} $Q_{\mathrm{to}}[i] = \bot$ \textbf{do} $\textsc{PIBT}(i)$

\State \pibtmod{$\mathbf{k}'\gets \textsc{Advance}(\mathbf{k}, Q_{\mathrm{to}})$ as described in Section~\ref{sec:augmented-configurations}}
\State \Return \pibtmod{$(Q_{\mathrm{to}}, \mathbf{k}')$}

\Procedure{PIBT}{$i$}
    \State $C \gets \mathcal N(Q_{\mathrm{from}}[i])
    \cup\{Q_{\mathrm{from}}[i]\}$
    \State \pibtmod{sort $C$ by distance to $\gamma_i(X)$, then occupancy}
    \ForAll{$v\in C$}
        \If{assigning $Q_{\mathrm{to}}[i] \gets v$ causes a collision}
            \State \textbf{continue}
        \EndIf
        \State $Q_{\mathrm{to}}[i] \gets v$
        \If{$\exists j \neq i$ such that
        $Q_{\mathrm{from}}[j] = v$ and $Q_{\mathrm{to}}[j] = \bot$}
            \If{$\textsc{PIBT}(j) = \textsc{Invalid}$}
                \State \textbf{continue}
            \EndIf
        \EndIf
        \State \Return \textsc{Valid}
    \EndFor
    \State $Q_{\mathrm{to}}[i] \gets Q_{\mathrm{from}}[i]$
    \State \Return \textsc{Invalid}
\EndProcedure
\end{algorithmic}
\end{algorithm}

Algorithm~\ref{alg:pibt-pc} presents PIBT-PC as an extension of the PIBT configuration generator in~\cite{okumura2023improvinglacamscalableeventually}. The standalone solver applies it repeatedly. After each transition, an agent's base priority resets to zero if it completes an event or rests at its final goal, and increases otherwise. PIBT-PC backtracks while constructing the current joint move but does not revisit earlier configurations. It is therefore incomplete.

\subsection{LaCAM-PC}
\label{sec:lacam-pc}

LaCAM-PC follows LaCAM's two-level search over augmented configurations, using PIBT-PC as its configuration generator. PIBT-PC proposes a preferred joint move, while a persistent low-level constraint tree lazily enumerates alternatives, allowing the search to reconsider earlier joint moves.
\paragraph{Lazy successor generation.}
Each high-level node $N$ represents an augmented configuration $X_N = (Q_N, \mathbf{k}_N)$ and owns a persistent low-level constraint tree. We write $q_i^N$ for the position of agent $i$ in $Q_N$. A low-level node $\Gamma$ specifies a partial assignment of next locations, where each assignment $(i, v) \in \Gamma$ satisfies $v \in \{q_i^N\} \cup \mathcal{N}(q_i^N)$. The root $\Gamma = \emptyset$ invokes PIBT-PC without additional constraints and therefore produces the preferred precedence-aware successor first. Expanding $\Gamma$ assigns the next unconstrained agent to each of its possible locations, after which constrained PIBT-PC attempts to complete the remaining joint move. As in LaCAM, a failure discards this move and leaves the subtree of $\Gamma$ in place. When $\Gamma$ constrains every agent, the resulting joint move is returned if it forms a valid transition from $Q_N$ and discarded otherwise. Hence, exhaustive low-level expansion eventually considers every valid successor.
\paragraph{Configuration search.}
LaCAM-PC maintains a LIFO frontier $\mathcal F$ and a state index that maps a previously discovered state to its existing node. Each activation of a node advances its persistent constraint tree until the next successor is produced. A newly discovered state is pushed onto $\mathcal F$, while its parent remains available until its low-level tree is exhausted. When a previously discovered state is encountered, its indexed node is reactivated rather than duplicated.
\paragraph{Completeness.}
The augmented state space is finite and contains at most $|V|^n\prod_{i\in\mathcal A}(m_i+1)$ states. Each low-level tree is finite, and its complete assignments enumerate every joint move from the corresponding state. A node leaves $\mathcal F$ only once its tree is exhausted, so every discovered node is resumed until all of its successors have been generated. LaCAM-PC therefore explores every reachable augmented state in finite time, returning a solution whenever one exists and reporting failure otherwise.

\subsection{LaCAM\textsuperscript{*}-PC}
\label{sec:lacam-star-pc}
\paragraph{Retained graph search.}
As in LaCAM, LaCAM-PC terminates upon finding its first solution. LaCAM\textsuperscript{*}-PC instead retains the discovered state-transition graph $\mathcal G^S = \bigl(\mathcal X^S, \mathcal E^S\bigr)$, where $\mathcal X^S$ contains the discovered augmented configurations and $\mathcal E^S$ contains the valid transitions discovered between them. Each transition $X \rightarrow Y$ has the edge cost $c(X, Y)$ induced by the objective in Section~\ref{sec:problem}. Let $g(X)$ be the lowest currently known cost of reaching $X$ from $X^0$. Whenever a discovered edge satisfies $g(X) + c(X, Y) < g(Y)$, LaCAM\textsuperscript{*}-PC updates the parent and cost of $Y$ and propagates the decrease through its retained outgoing edges. When a cheaper goal state is found, it replaces the incumbent and the search continues. Since the legal continuations from an augmented state and their costs are independent of the path used to reach it, a lower-cost path to the same $(Q, \mathbf{k})$ may safely replace its current parent.
\paragraph{Admissible heuristics.}
LaCAM\textsuperscript{*}-PC uses an admissible estimate of the remaining loss to prune states that cannot improve the current incumbent. Let $\ell_i^j = \operatorname{loc}(e_i^j)$ and $d^+(u,v) = \max\{1, d(u,v)\}$, where $d(u,v)$ is the shortest-path distance in $G$. We first generalize LaCAM\textsuperscript{*}'s heuristic, which sums each agent's distance to its goal~\cite{okumura2023improvinglacamscalableeventually}, to ordered goal sequences. Treating each agent independently, its remaining loss is lower-bounded by
\[
    r_i(X) =
        \begin{cases}
            d(q_i, \ell_i^{m_i}),           & \hspace{-0.5em} k_i = m_i, \\[1mm]
            d^+(q_i, \ell_i^{k_i + 1}) + \displaystyle \sum_{j = k_i + 1}^{m_i - 1} d^+(\ell_i^j, \ell_i^{j+1}),    & \hspace{-0.5em} k_i < m_i.
        \end{cases}
\]
The corresponding remaining-chain bound is $h_{\mathrm{chain}}(X) = \textstyle \sum_{i \in \mathcal A} r_i(X)$. It accounts for the motion required to complete the remaining goals while ignoring collisions and external precedence constraints. We strengthen this relaxation using a residual STN over the unfinished events $\mathcal E_X = \mathcal E \setminus \mathcal C(\mathbf{k})$. For each $e \in \mathcal E_X$, let $\theta_X(e)$ be a lower bound on its completion time relative to $X$. The temporal network contains
\[
    \begin{alignedat}{2}
        \theta_X(a_i(\mathbf{k}))
        & \geq
        d^+\!\left(q_i, \ell_i^{k_i+1}\right)
        && \quad \text{\scriptsize active-event travel},
        \\
        \theta_X(e_i^{j+1})
        & \geq
        \theta_X(e_i^j) + d^+(\ell_i^j, \ell_i^{j+1})
        && \quad \text{\scriptsize goal-sequence order},
        \\
        \theta_X(v)
        & \geq
        \theta_X(u) + 1
        && \quad \text{\scriptsize external precedence}.
    \end{alignedat}
\]

The first constraint is added for each unfinished agent, the second for $j = k_i + 1,\ldots, m_i-1$, and the third for residual precedence edges $(u, v) \in \mathcal P_{\mathrm{ext}}$ with $u, v \in \mathcal E_X$. Constraints whose predecessors are already complete are discharged. Since the event graph $\mathcal{G}^{\mathrm{eve}}$ is acyclic, the earliest feasible values $\theta_X$ are obtained by a topological longest-path computation. The resulting temporal bound is
\[
h_{\mathrm{STN}}(X) = \sum_{\substack{i \in \mathcal A \\ k_i < m_i}} \theta_X(e_i^{m_i}) + \sum_{\substack{i \in \mathcal A \\ k_i = m_i}} d(q_i, \ell_i^{m_i}).
\]
Every valid continuation satisfies these constraints, and each unfinished agent's final completion time lower-bounds its remaining loss. A completed agent contributes at least its distance back to its final goal. Unrolling the first two constraint families along agent $i$'s remaining chain gives $\theta_X(e_i^{m_i}) \geq r_i(X)$, while the constraints from $\mathcal P_{\mathrm{ext}}$ only increase $\theta_X$. Hence, $h_{\mathrm{chain}}(X) \leq h_{\mathrm{STN}}(X) \leq J^*(X)$, where $J^*(X)$ is the optimal remaining loss from $X$.
\paragraph{Pruning.}
Once an incumbent goal node $N^{\mathrm{goal}}$ is available, LaCAM\textsuperscript{*}-PC discards a node $N$ when
\[
    f(X_{N^{\mathrm{goal}}}) \leq f(X_N), \qquad f(X_N) = g(X_N) + h(X_N).
\]
Since $h(X_{N^{\mathrm{goal}}}) = 0$, this condition is equivalent to $g(X_N) + h(X_N) \geq J_{\mathrm{inc}}$ where $J_{\mathrm{inc}} = g(X_{N^{\mathrm{goal}}})$ is the incumbent cost. Discarded nodes retain their low-level trees and are reinserted into the frontier if subsequent cost propagation decreases $g(X_N)$ below $J_{\mathrm{inc}} - h(X_N)$.
\paragraph{Eventual optimality.}
Without time or memory limits, the persistent low-level trees enumerate every successor of every reachable augmented state. LaCAM\textsuperscript{*}-PC retains each discovered transition and propagates every decrease in path cost, while admissible pruning excludes only states that cannot improve the incumbent. Therefore, if a solution exists, exhaustion of the frontier certifies the incumbent as an optimal sum-of-loss solution and exhaustion without an incumbent certifies that no solution exists.

\section{Experimental Evaluation}
\label{sec:experiments}

Our experiments address three research questions: \textbf{(RQ1)} how the proposed methods compare with CBS-PC and PBS-PC in coverage and solution quality, \textbf{(RQ2)} how they scale across agents, precedence constraints, maps, task depths, and dependency structures, and \textbf{(RQ3)} how precedence donation, STN guidance, and anytime refinement affect performance.

\subsection{Experimental Setup}
\label{sec:experimental-setup}
\paragraph{Benchmark.}
We evaluate our methods against CBS-PC and PBS-PC on 5,200 fixed-assignment MAPF-PC instances across fourteen four-connected maps~\cite{mapf_benchmarks}. Standard-scale instances span tens to 1,000 agents, with at most eight goals per agent and $|\mathcal P_{\mathrm{ext}}| \le 8{,}000$. A stress suite adding two maps has up to 6,000 agents and 12,000 goals.

\begin{table}[t]
    \centering
    \begin{tabular}{lcc}
        \toprule
         & \multicolumn{2}{c}{Excess sum of loss (\%)} \\
        \cmidrule(lr){2-3}
        Method & vs.\ CBS-PC & vs.\ PBS-PC \\
        \midrule
        PIBT-PC     & $+2.3$ & $+6.9$ \\
        LaCAM-PC    & $+1.8$ & $+2.2$ \\
        LaCAM\textsuperscript{*}-PC   & $+1.1$ & $+2.7$ \\
        \bottomrule
    \end{tabular}
    \caption{Paired solution quality. Geometric mean of per-instance sum-of-loss ratios against each reference solver, over instances solved by both methods. Lower is better.}
    \label{tab:paired-quality}
\end{table}
\paragraph{Protocol.}
All methods were implemented in C++. CBS-PC and PBS-PC were adapted to optimize the same sum-of-loss objective as the proposed methods, so CBS-PC remains optimal (Appendix A.3). Unless otherwise specified, each run was limited to 30 seconds. This is stricter than the 300-second limit used in the original MAPF-PC evaluation~\cite{mapf-pc-zhang}, since our work targets the scalability regime. At 300 seconds, CBS-PC and PBS-PC solve 7\% and 36\% of a stratified sample, against 92\% for LaCAM\textsuperscript{*}-PC at 30 seconds (Appendix D.6). Experiments were conducted on an Intel Core i9-14900K with 62~GiB of RAM, running Ubuntu 24.04 with GCC 13.3. We report success rate, search time and sum of loss. For LaCAM\textsuperscript{*}-PC, we report time to its first incumbent, while solution quality uses the best incumbent found by the end. Success-rate uses Wilson 95\% intervals.

\subsection{Overall Performance and Solution Quality}
\label{sec:overall-results}

We first address \textbf{RQ1} on 5,020 standard-scale instances across twelve maps. These include controlled conditions with 30-100 agents and 80-280 external precedence constraints, as well as broader conditions with tens to 1,000 agents, up to eight goals per agent, and external-precedence ratios $\rho \in \{0, 0.25, 1\}$, where $\rho = |\mathcal P_{\mathrm{ext}}| / \sum_{i \in \mathcal A} m_i$.

Figure~\ref{fig:overall_result} reports the cumulative fraction of instances solved over time. PIBT-PC reaches 70.4\% coverage, while LaCAM-PC and LaCAM\textsuperscript{*}-PC reach 89.3\% and 91.7\%, against 2.6\% for CBS-PC and 24.0\% for PBS-PC. Searching over augmented configurations solves over 1,000 instances that PIBT-PC alone misses. On common successes, PIBT-PC, LaCAM-PC, and LaCAM\textsuperscript{*}-PC exceed CBS-PC's geometric-mean sum of loss by 2.3\%, 1.8\%, and 1.1\%, and PBS-PC's by 6.9\%, 2.2\%, and 2.7\% (Table~\ref{tab:paired-quality}). Both LaCAM variants therefore achieve expanded coverage at a small cost in solution quality.

\subsection{Controlled Scalability}
\label{sec:controlled-scalability}

\begin{figure}[t]
  \centering
  \includegraphics[width=\linewidth]{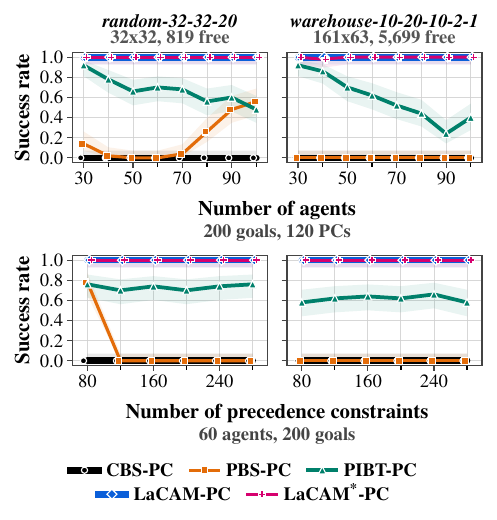}
  \caption{Controlled scalability on \texttt{random-32-32-20} (left) and \texttt{warehouse-10-20-10-2-1} (right) maps. All conditions use 200 goal events. The top row varies number of agents from 30 to 100 with $|\mathcal P_{\mathrm{ext}}| = 120$ while the bottom row varies $|\mathcal P_{\mathrm{ext}}|$ from 80 to 280 with 60 agents. Each point aggregates 50 instances.}
  \label{fig:controlled-scaling}
\end{figure}

We address \textbf{RQ2} through two controlled sweeps over agents and precedence constraints spanning 1,300 unique instances. Figure~\ref{fig:controlled-scaling} shows that LaCAM-PC and LaCAM\textsuperscript{*}-PC maintain essentially complete coverage, solving 1,300 and 1,299 respectively. PIBT-PC degrades as spatial coordination becomes harder, particularly in the warehouse, while CBS-PC solves no instances, even at 300 seconds (Appendix D.6). PBS-PC succeeds only on the random map, where it improves at larger agent counts as per-agent sequences shorten, partly offsetting the additional spatial congestion.

Increasing the number of precedence constraints has little effect on PIBT-PC or either LaCAM variant. Both LaCAM methods solve every condition, while PIBT-PC remains between 70\% and 76\% success on the random map and between 58\% and 66\% on the warehouse map. PBS-PC falls from 78\% at 80 constraints to zero at higher levels on the random map and solves no warehouse instances. These results show that configuration search remains robust to both spatial congestion and precedence density, whereas PIBT-PC remains limited by its inability to revisit earlier configurations.

\subsection{Maps and Precedence Structures}
\label{sec:generality}

\begin{figure}[t]
  \centering
  \includegraphics[width=\linewidth]{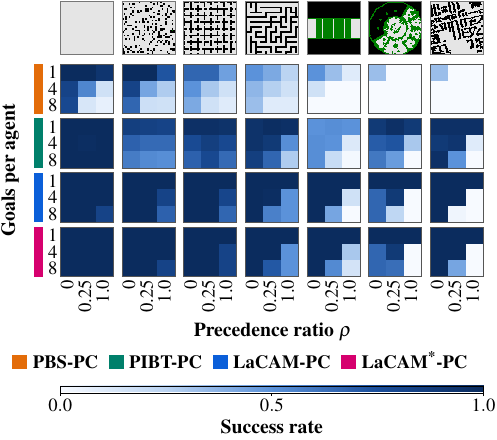}
  \caption{Success rates across 3,240 instances spanning open, random, room, maze, warehouse, game, and city environments (left to right). Colored row blocks are methods, with goals per agent $\{1, 4, 8\}$ as rows and $\rho \in \{0, 0.25, 1\}$ as columns. Cells aggregate all agent loads and instances under a 30-second limit. Appendix D.1 reports per-map metrics.}
  \label{fig:core-coverage}
\end{figure}

\begin{figure}[t]
  \centering
  \includegraphics[width=\linewidth]{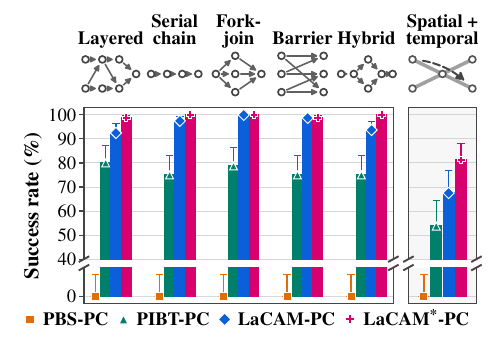}
  \caption{Precedence-structure robustness. Success rates on five matched DAG families with identical spatial instances, goal sequences, and effective precedence counts. Spatially coupled instances (\emph{spatial + temporal}) are shown separately because both dependency placement and goal geometry change. PBS-PC solves no instances in any condition.}
  \label{fig:precedence-structure}
\end{figure}

Figure~\ref{fig:core-coverage} extends the controlled-scaling comparison to a broader range of MAPF-PC conditions. PBS-PC deteriorates rapidly as goal sequences lengthen and external precedence increases, particularly on warehouse, game, and city maps. PIBT-PC is more robust, but its coverage also falls when long goal sequences and dense precedence interact with constrained spatial topologies. LaCAM-PC and LaCAM\textsuperscript{*}-PC maintain high coverage across open, random, room, and maze maps, with most failures concentrated in the hardest warehouse, game, and city conditions. LaCAM\textsuperscript{*}-PC recovers additional coverage in several of the hardest cells, where both spatial and temporal coordination are difficult.

Beyond aggregate coverage, we test whether performance depends on how precedence constraints are organized. The experiment contains 480 instances over four maps, with up to 1,000 agents and four or eight goals per agent. For each base instance, we generate five matched instances that share the same map, starts, goal sequences, and number of external precedence constraints. They differ only in dependency patterns as shown in Figure~\ref{fig:precedence-structure}(top). Layered graphs stage workflows with parallel activity, serial chains model long handoff sequences, fork-join graphs synchronize parallel subtasks, barriers require a broad set of tasks to finish before the next phase begins, and hybrids combine these patterns. We separately evaluate spatially coupled dependencies, where precedence relations coincide with shared locations, so temporal order and physical access interact.

Figure~\ref{fig:precedence-structure} shows that LaCAM-PC and LaCAM\textsuperscript{*}-PC remain robust across all five matched precedence structures, whereas PIBT-PC is less reliable and PBS-PC, at these agent counts, solves none. Spatial coupling makes the problem substantially harder, reducing success to 54\%, 68\%, and 81\% for PIBT-PC, LaCAM-PC, and LaCAM\textsuperscript{*}-PC, respectively. The larger gap between LaCAM-PC and LaCAM\textsuperscript{*}-PC in this setting suggests that retained-graph search is most useful when both spatial and temporal coordination are difficult.

\subsection{Large-Scale Performance}
\label{sec:stress-results}

\begin{table}[t]
  \centering
  \setlength{\tabcolsep}{3.5pt}
  \definecolor{rowgray}{gray}{0.93}
  \begin{tabular}{@{}clcccc@{}}
    \toprule
    & & \multicolumn{2}{c}{1 goal/agent} & \multicolumn{2}{c}{2 goals/agent} \\
    \cmidrule(lr){3-4} \cmidrule(lr){5-6}
    Map & Method & $\rho\!=\!.25$ & $\rho\!=\!1$ & $\rho\!=\!.25$ & $\rho\!=\!1$ \\
    \midrule
    \multirow{3}{*}{\includegraphics[width=10.5mm]{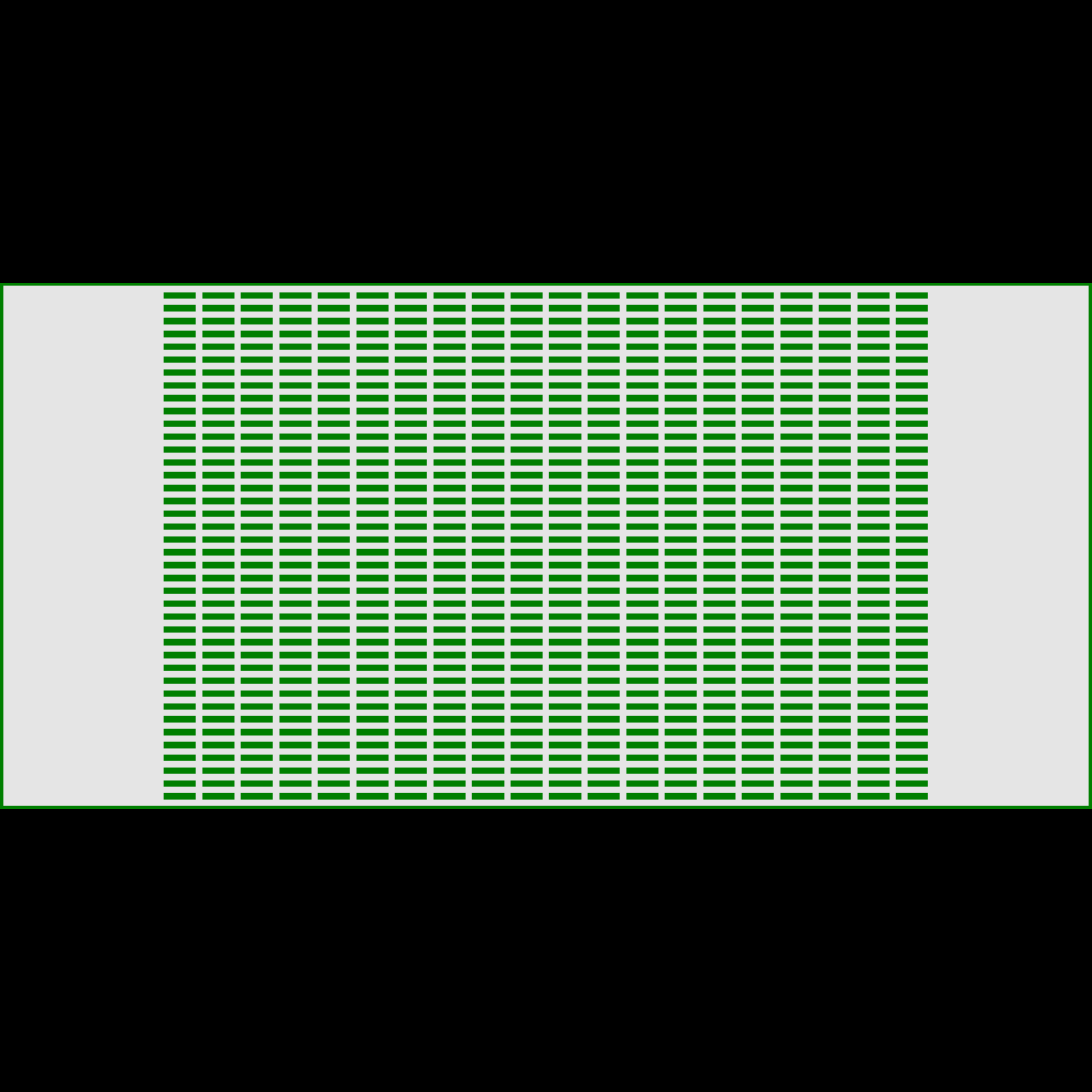}}
      & PIBT-PC & \textbf{1}/\textbf{1}/.4 & \textbf{1}/.6/0 & \textbf{1}/\textbf{1}/.2 & 0/0/0 \\
      & LaCAM-PC & \textbf{1}/\textbf{1}/\textbf{1} & \textbf{1}/\textbf{1}/0 & \textbf{1}/\textbf{1}/\textbf{1} & 0/0/0 \\
      & LaCAM\textsuperscript{*}-PC & \textbf{1}/\textbf{1}/\textbf{1} & \textbf{1}/.8/0 & \textbf{1}/\textbf{1}/.8 & 0/0/0 \\
    \midrule
    \multirow{3}{*}{\includegraphics[width=10.5mm]{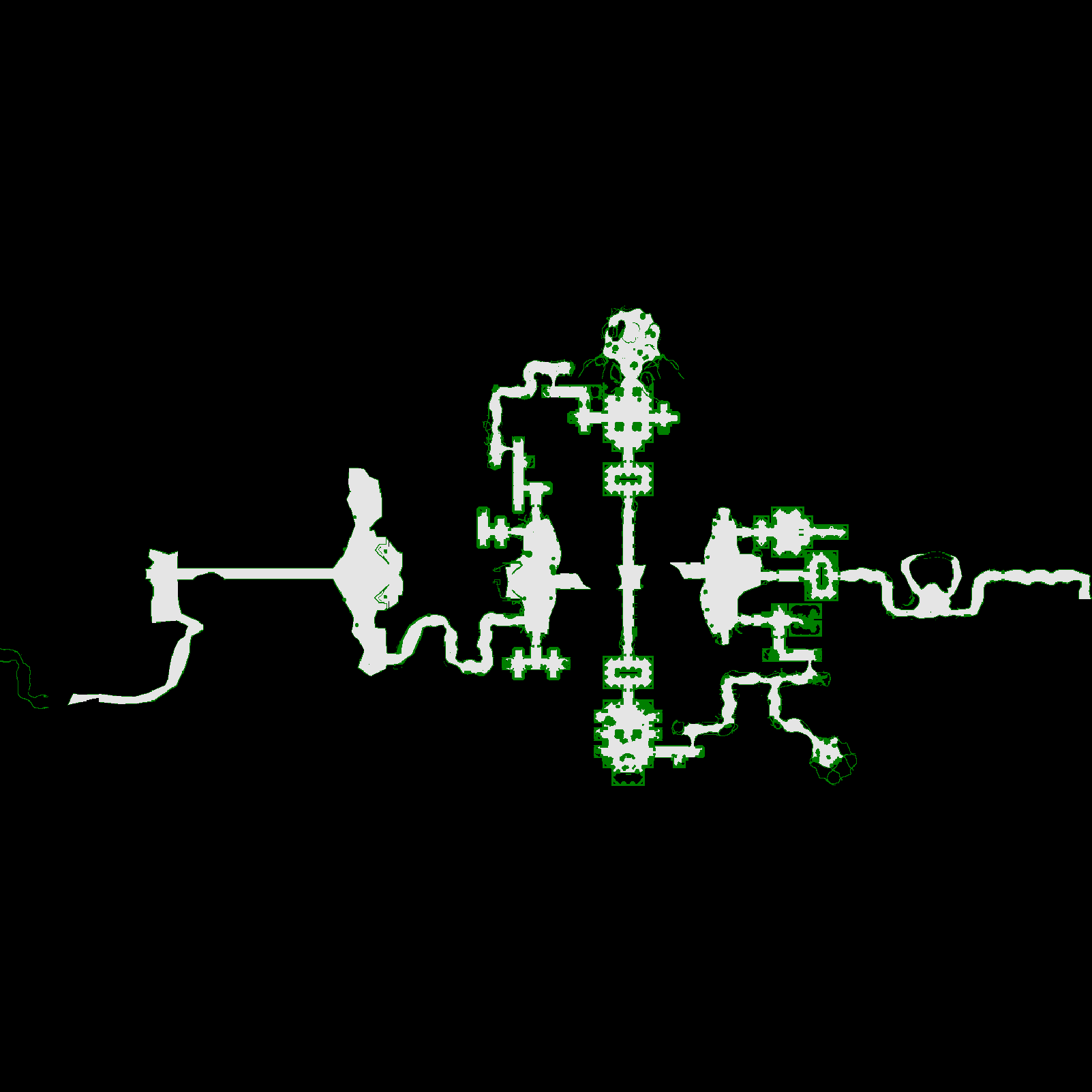}}
      & \cellcolor{rowgray}PIBT-PC & \cellcolor{rowgray}\textbf{1}/\textbf{.4}/0 & \cellcolor{rowgray}\textbf{1}/0/0 & \cellcolor{rowgray}\textbf{1}/0/0 & \cellcolor{rowgray}0/0/0 \\
      & \cellcolor{rowgray}LaCAM-PC & \cellcolor{rowgray}\textbf{1}/0/0 & \cellcolor{rowgray}\textbf{1}/0/0 & \cellcolor{rowgray}\textbf{1}/0/0 & \cellcolor{rowgray}0/0/0 \\
      & \cellcolor{rowgray}LaCAM\textsuperscript{*}-PC & \cellcolor{rowgray}\textbf{1}/0/0 & \cellcolor{rowgray}\textbf{1}/0/0 & \cellcolor{rowgray}\textbf{1}/0/0 & \cellcolor{rowgray}0/0/0 \\
    \midrule
    \multirow{3}{*}{\includegraphics[width=10.5mm]{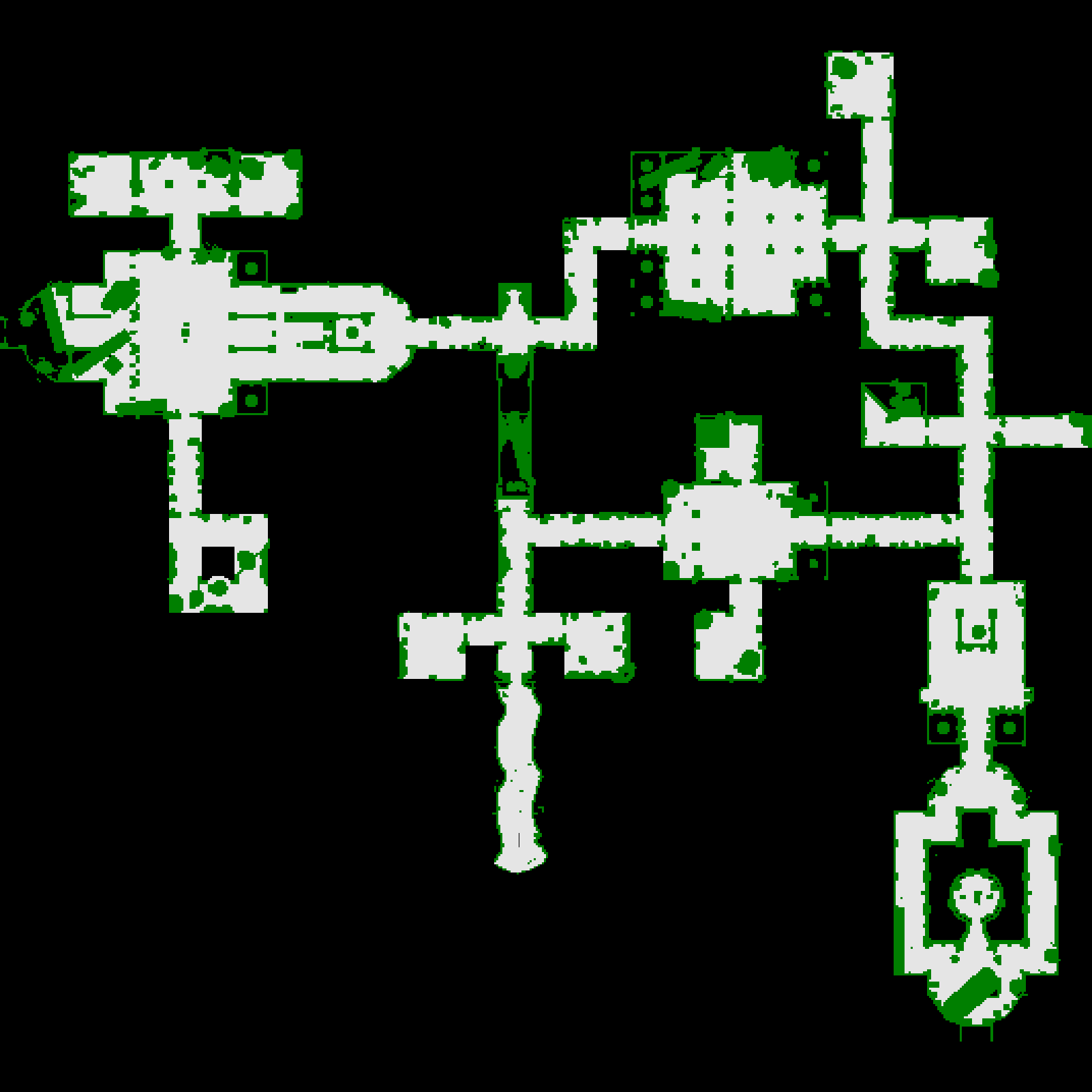}}
      & PIBT-PC & 0/0/0 & \textbf{.6}/0/0 & 0/0/0 & 0/0/0 \\
      & LaCAM-PC & 0/0/0 & .4/0/0 & \textbf{.2}/0/0 & 0/0/0 \\
      & LaCAM\textsuperscript{*}-PC & \textbf{.2}/0/0 & .2/0/0 & \textbf{.2}/0/0 & 0/0/0 \\
    \bottomrule
  \end{tabular}
  \caption{Large-scale success rates across three maps with one or two goals
  per agent and external-precedence ratios $\rho \in \{0.25, 1\}$. Each entry
  gives the fraction of five instances solved within 300 seconds at
  $|\mathcal A| = 2{,}000\,/\,4{,}000\,/\,6{,}000$ agents. The best value per
  agent count, column, and map is in bold. Map thumbnails, top to bottom:
  \texttt{warehouse-20-40-10-2-2}, \texttt{orz900d}, \texttt{brc202d}.}
  \label{tab:stress-coverage}
\end{table}

Table~\ref{tab:stress-coverage} shows that agent count alone does not determine the large-scale boundary as it also depends on spatial topology. At matched task and precedence settings, coverage ranges from near complete on the warehouse map to almost none on \texttt{brc202d}. Most notably, LaCAM-PC solves all five warehouse instances with 6,000 agents and 12,000 goal events at $\rho = 0.25$. Across all three maps and every agent count, no method solves any instance with two goals per agent at $\rho = 1$. These results suggest that goal-sequence length and precedence density can be more limiting than raw agent count. Of the 180 stress instances, LaCAM-PC solves 58, LaCAM\textsuperscript{*}-PC 56, and PIBT-PC 51, so the two search methods are effectively tied. PIBT-PC nevertheless outperforms both search methods in two conditions on the irregular maps, showing that configuration search overhead need not pay off within a fixed 300-second budget. These conditions define the current large-scale frontier where search-based coverage extends to 6,000 agents on structured maps, while irregular topologies with dense precedence remain open.

\subsection{Ablations and Anytime Performance}
\label{sec:ablations}
\begin{figure}[!t]
  \centering
  \begin{minipage}[t]{0.4\columnwidth}
    \centering
    \includegraphics[width=\linewidth]{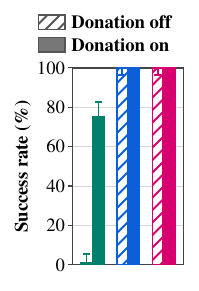}
  \end{minipage}
  \hfill
  \begin{minipage}[t]{0.59\columnwidth}
    \centering
    \includegraphics[width=\linewidth]{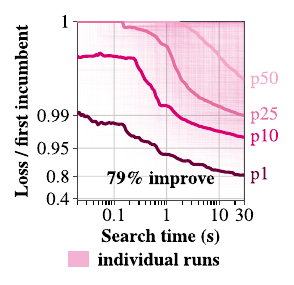}
  \end{minipage}
  \caption{Left: Effect of precedence donation on a balanced subset of the benchmark. Bars show success rates with donation disabled and enabled under a 30-second limit for \textcolor{pibtpc}{PIBT-PC}, \textcolor{lacampc}{LaCAM-PC}, and \textcolor{lacamstarpc}{LaCAM\textsuperscript{*}-PC} (left to right). Right: Anytime refinement of LaCAM\textsuperscript{*}-PC over successful runs. Incumbent loss is normalized by the first feasible solution of each run. Faint traces show runs that improve, bold curves show different percentiles among runs with an incumbent at each search time. Lower values indicate better solutions.}
  \label{fig:ablation-anytime}
\end{figure}

\paragraph{Precedence donation.}
Addressing \textbf{RQ3}, the left panel of Figure~\ref{fig:ablation-anytime} isolates the effect of precedence donation. For PIBT-PC, enabling donation increases success from 1\% to 75\%, showing that transferring priority toward prerequisite owners is critical when each generated joint move is committed. LaCAM-PC and LaCAM\textsuperscript{*}-PC solve every instance with or without donation. This is expected, because donation only changes the order in which successors are tried, and lazy enumeration eventually generates every successor.

\paragraph{Anytime refinement.}
The right panel of Figure~\ref{fig:ablation-anytime} shows that improvement continues well after the first solution is found. LaCAM\textsuperscript{*}-PC improves its first incumbent in 79.0\% of successful runs within 30 seconds. Although the median gain is low, 10\% of runs improve by at least 2.9\% and 1\% by at least 18.8\%. The corresponding percentile curves continue decreasing throughout the time limit, showing that retained-graph exploration and rewiring remain productive rather than merely refining solutions right after discovery.
\paragraph{Residual temporal bound.}
Replacing $h_{\mathrm{chain}}$ with $h_{\mathrm{STN}}$ lowers generated
successors and constraint-tree nodes by about 11\%, so the residual bound reduces search effort. Per-structure results are in Appendix D.5.

\section{Conclusion}
\label{sec:conclusion}

We introduced a scalable configuration-based framework for MAPF-PC with ordered goal sequences and arbitrary acyclic precedences. PIBT-PC extends priority inheritance through precedence donation, and LaCAM-PC embeds it within complete lazy configuration search. LaCAM\textsuperscript{*}-PC retains and rewires the explored graph to provide anytime improvement, and an admissible temporal bound accounting for precedence delay further reduces its search effort. Our methods solve 91.7\% of the standard instances, against at most 24.0\% for baselines, and the LaCAM variants remain within 3\% of both baselines on common successes.

Priority guidance is crucial where decisions are irreversible. Precedence donation raises PIBT-PC's coverage from 1\% to 75\%, but has minimal effect once lazy enumeration recovers the same successors. The 6,000-agent warehouse instances also prove easier than the 2,000-agent \texttt{brc202d} ones, so coverage is limited by the interaction of goal-sequence length, precedence density, and map structure rather than team size, suggesting that successor generation and search scheduling should adapt to this structure.

\section*{Acknowledgments}
We gratefully acknowledge support from The Boeing Company. We thank the AI Lab of Prof.\ Dr.-Ing.\ Jane Jean Kiam for their help with the TurtleBot hardware demonstrations. The views and conclusions contained in this document are those of the authors and should not be interpreted as representing the official policies, either expressed or implied, of the sponsoring organizations or agencies.

\bibliography{aaai2027}

\clearpage
\appendix
\section{Additional Algorithmic Details}
\label{app:algorithms}

Table~\ref{tab:appendix-notation} summarizes the notation used in the main paper and this appendix, grouped by problem instance, augmented search state, agent priorities, objective, and search structures. This section provides the algorithmic details omitted from the main paper. We focus on the MAPF-PC-specific modifications and refer to the original PIBT, LaCAM, and LaCAM\textsuperscript{*} descriptions for inherited search mechanics~\cite{Okumura_2022,okumura2022lacamsearchbasedalgorithmquick,
okumura2023improvinglacamscalableeventually}.

The three planners build on PIBT, LaCAM, and LaCAM\textsuperscript{*}, respectively. PIBT-PC keeps the construction of one collision-free joint move by priority inheritance with backtracking, and adds the augmented state $X = (Q, \mathbf{k})$ with its progress update, the active-event targets $\gamma_i(X)$, and precedence donation over $\mathcal G_X^{\mathrm{don}}$. LaCAM-PC keeps the two-level lazy search with persistent constraint trees and a LIFO frontier, and runs it over augmented configurations with PIBT-PC as its configuration generator. LaCAM\textsuperscript{*}-PC keeps the retained graph, rewiring, and bound pruning, generalizes its admissible heuristic to goal sequences as the remaining-chain bound, and adds the residual STN bound for precedence.

\begin{table}[!t]
\centering
\setlength{\tabcolsep}{3pt}
\caption{Notation used in the main paper and this appendix.}
\label{tab:appendix-notation}
    \begin{tabularx}{\columnwidth}{@{}lX@{}}
    \toprule
    Symbol & Meaning \\
    \midrule
    \multicolumn{2}{@{}l}{\itshape Instance} \\
    $G=(V,E)$ & Graph of locations and available moves \\
    $\mathcal A$ & Agent set, $|\mathcal A| = n$ \\
    $s_i$, $m_i$ & Start vertex and goal count of agent $i$ \\
    $e_i^j$, $\ell_i^j$ & $j$th goal event of agent $i$ and its location \\
    $\mathcal E$ & Set of all goal events \\
    $\mathcal P_{\mathrm{seq}}$, $\mathcal P_{\mathrm{ext}}$ &
      Within-agent and inter-agent precedence edges \\
    $\mathcal G^{\mathrm{eve}}$ & Event graph $(\mathcal E, \mathcal P)$ \\
    $\operatorname{pred}(e)$ & Predecessors of event $e$ \\
    $\rho$ & Precedence ratio
      $|\mathcal P_{\mathrm{ext}}| / \sum_i m_i$ \\
    $d(u,v)$, $d^+(u,v)$ & Shortest-path distance and $\max\{1, d(u,v)\}$ \\
    \addlinespace[3pt]
    \multicolumn{2}{@{}l}{\itshape Augmented state} \\
    $Q$, $q_i$ & Configuration and agent $i$'s location in it \\
    $\mathbf k$, $k_i$ & Progress vector and completed prefix length \\
    $X=(Q,\mathbf k)$ & Augmented state \\
    $\mathcal C(\mathbf k)$ & Events complete in $\mathbf k$ \\
    $a_i(\mathbf k)$ & Active event of agent $i$ \\
    $\mathcal U_i(X)$ & Incomplete predecessors of $a_i(\mathbf k)$ \\
    $\gamma_i(X)$ & Target location of agent $i$ \\
    \addlinespace[3pt]
    \multicolumn{2}{@{}l}{\itshape Agent priorities} \\
    $\eta_i$, $w_i$ & Waiting value and total work distance \\
    $p_i$, $\widehat p_i$ & Base and effective priority \\
    $\mathcal G_X^{\mathrm{don}}$, $\mathcal E_X^{\mathrm{don}}$ &
      Precedence-donation graph and its edges \\
    $\prec_X$ & Motion order at state $X$ \\
    \addlinespace[3pt]
    \multicolumn{2}{@{}l}{\itshape Objective} \\
    $\Pi$, $H$ & Joint path and its horizon \\
    $\tau_\Pi(e)$ & Completion time of event $e$ under $\Pi$ \\
    $c(X,Y)$ & Transition cost \\
    $J(\Pi)$, $J^*(X)$ & Sum of loss and optimal remaining loss \\
    \addlinespace[3pt]
    \multicolumn{2}{@{}l}{\itshape Search structures} \\
    $\Gamma$, $\mathcal T_N$ & Low-level node and constraint tree \\
    $\mathcal F$, $\mathcal I$ & Frontier and state index \\
    $\mathcal G^{\mathrm S}$ & Retained state-transition graph \\
    $g(X)$, $h(X)$ & Path cost and heuristic \\
    $h_{\mathrm{chain}}$, $h_{\mathrm{STN}}$ &
      Remaining-chain and residual-STN bounds \\
    $\theta_X(e)$ & Earliest completion bound for $e$ \\
    \bottomrule
    \end{tabularx}
\end{table}

\subsection{PIBT-PC Details}
\label{app:pibt-details}

\paragraph{Base priorities.}
Standalone PIBT-PC maintains a dynamic waiting value $\eta_i$ for each agent and a fixed work distance
\[
w_i = d(s_i,\ell_i^1) + \sum_{j = 1}^{m_i - 1} d(\ell_i^j, \ell_i^{j + 1}),
\]
where $\ell_i^j = \operatorname{loc}(e_i^j)$. The base priority is the lexicographic pair $p_i = (\eta_i, w_i)$, so agents that have waited longer are served first, and among equal waiting times those with more total work to do are preferred. Initially, $\eta_i = 0$. After a transition, $\eta_i$ resets to zero if agent $i$ completes an event. Otherwise, it increases while the agent has unfinished work, or has completed its events but remains away from its final goal, since such an agent still incurs loss on every transition. A completed agent at its final goal has $\eta_i = 0$.

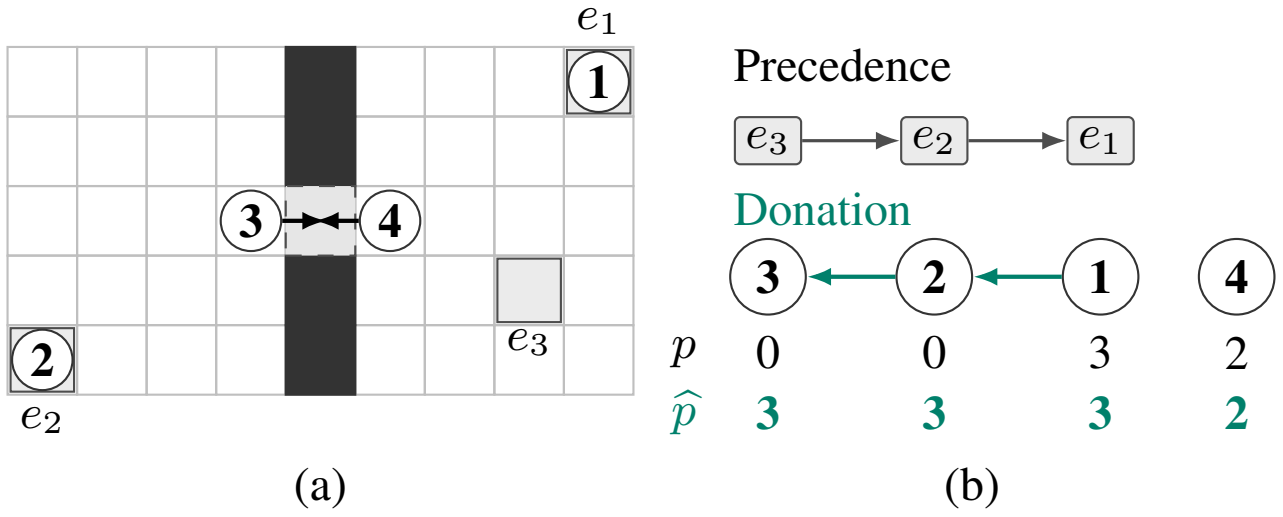
\begin{figure}[t]
\centering
\begin{tikzpicture}[
    cell/.style={draw=black!25, minimum size=0.46cm, inner sep=0pt},
    wall/.style={fill=black!80, draw=black!80, minimum size=0.46cm, inner sep=0pt},
    goal/.style={draw=black!70, fill=black!8, minimum size=0.42cm, inner sep=0pt, font=\small},
    agent/.style={circle, draw=black!80, fill=white, minimum size=0.40cm, inner sep=0pt, font=\small\bfseries},
    move/.style={-{Latex[length=1.6mm]}, line width=0.8pt, black},
    don/.style={-{Latex[length=1.6mm]}, line width=0.8pt, pibtpc},
    prec/.style={-{Latex[length=1.6mm]}, line width=0.6pt, black!70},
    ev/.style={draw=black!70, fill=black!8, rounded corners=1pt, font=\small, inner sep=2pt},
    ag/.style={circle, draw=black!80, minimum size=0.50cm, inner sep=0pt, font=\small\bfseries},
]
\foreach \x in {0,...,8} \foreach \y in {0,...,4} \node[cell] at (0.46*\x, 0.46*\y) {};
\foreach \y in {0,1,3,4} \node[wall] at (0.46*4, 0.46*\y) {};
\node[draw=black!70, dashed, fill=black!10, minimum size=0.46cm, inner sep=0pt] at (0.46*4, 0.46*2) {};
\node[goal] at (0.46*8, 0.46*4) {}; \node[agent] (a1) at (0.46*8, 0.46*4) {1};
\node[goal] at (0.46*0, 0.46*0) {}; \node[agent] (a2) at (0.46*0, 0.46*0) {2};
\node[goal, label={[font=\small, inner sep=1pt]below:$e_3$}] at (0.46*7, 0.46*1) {};
\node[agent] (a3) at (0.46*3, 0.46*2) {3};
\node[agent] (a4) at (0.46*5, 0.46*2) {4};
\node[font=\small, inner sep=1pt] at (0.46*8, 0.46*4+0.40) {$e_1$};
\node[font=\small, inner sep=1pt] at (0.46*0, 0.46*0-0.40) {$e_2$};
\draw[move] (a3.east) -- (0.46*4+0.04, 0.46*2);
\draw[move] (a4.west) -- (0.46*4-0.04, 0.46*2);
\node[font=\small] at (0.46*4, -0.85) {(a)};
\begin{scope}[xshift=4.55cm]
\node[font=\small, anchor=west] at (-0.1, 1.95) {Precedence};
\node[ev] (e3) at (0.25, 1.45) {$e_3$};
\node[ev] (e2) at (1.35, 1.45) {$e_2$};
\node[ev] (e1) at (2.45, 1.45) {$e_1$};
\draw[prec] (e3) -- (e2); \draw[prec] (e2) -- (e1);
\node[font=\small, anchor=west, text=pibtpc] at (-0.1, 1.0) {Donation};
\node[ag] (d1) at (2.45, 0.55) {1};
\node[ag] (d2) at (1.35, 0.55) {2};
\node[ag] (d3) at (0.25, 0.55) {3};
\node[ag] (d4) at (3.35, 0.55) {4};
\draw[don] (d1) -- (d2); \draw[don] (d2) -- (d3);
\node[font=\small, anchor=east] at (-0.1, 0.05) {$p$};
\node[font=\small, anchor=east, text=pibtpc] at (-0.1, -0.35) {$\widehat p$};
\foreach \x/\a/\b in {2.45/3/3, 1.35/0/3, 0.25/0/3, 3.35/2/2} {
  \node[font=\small] at (\x, 0.05) {\a};
  \node[font=\small\bfseries, text=pibtpc] at (\x, -0.35) {\b};
}
\node[font=\small] at (1.6, -0.85) {(b)};
\end{scope}
\end{tikzpicture}
\caption{Precedence donation on a small instance. (a) Agent 1 waits at its active event $e_1$, which requires $e_2$ of agent 2, which in turn requires $e_3$ of agent 3. Agents 3 and 4 both want the doorway (dashed). (b) Precedence edges point from each event to the event it enables, and donation edges run the other way, from blocked agents to the owners of their unfinished predecessors. Without donation, agent 4 has the higher priority ($p_4 = 2 > p_3 = 0$), takes the doorway, and agents 1 to 3 keep waiting. With donation, agent 3 inherits the priority of agent 1 through agent 2 ($\widehat p_3 = 3 > 2$), crosses first, and the blocked chain can complete. Here $p_i$ is the base priority of agent $i$ and $\widehat p_i$ its effective priority after donation, shown as single numbers for illustration.}
\label{fig:appendix-donation}
\end{figure}

\paragraph{Effective priorities and motion order.}
Effective priorities are initialized as $\widehat p_i = p_i$ and updated by
\[
\widehat p_j \leftarrow \max\{\widehat p_j, \widehat p_i\} \qquad \forall (i, j) \in \mathcal E_X^{\mathrm{don}}
\]
until no value changes. Multiple donations combine by maximum rather than addition, which prevents long dependency chains from accumulating priority beyond that of their most urgent agent. With $\widehat p_i=(\widehat\eta_i, \widehat w_i)$, agents are ordered by effective priority, then by whether the agent is enabled, then by its base priority, with a fixed seeded value and agent index breaking remaining ties. Comparing effective priority before enablement means a blocked agent with greater donated urgency may precede an enabled one, since donation has already routed urgency towards the owners of the blocking work. Enablement separates agents only when their effective priorities are equal. Completed agents receive no donation but remain available for spatial coordination. Figure~\ref{fig:appendix-donation} illustrates donation on a small instance.

\paragraph{Candidate ordering.}
Each unfinished agent targets its active event and each completed agent targets its final goal, as specified by $\gamma_i(X)$, so an agent's precedence status determines which target its candidates are ranked against. Candidates are the current and the adjacent vertices, ordered by
\[
\bigl( d(v, \gamma_i(X)), \mathbf{1}[v\text{ is currently occupied}] \bigr),
\]
preferring shorter moves and, among equal-distance candidates, currently unoccupied vertices so that fewer agents need to be displaced. Remaining ties are broken deterministically by a fixed seed. Precedence therefore shapes the search through the donated motion order and through each agent's target, rather than through an additional term in the ranking key. Standalone PIBT-PC uses this ranking alone. The generator used inside LaCAM-PC additionally applies two spatial heuristics inherited from LaCAM~\cite{okumura2022lacamsearchbasedalgorithmquick,
okumura2023improvinglacamscalableeventually}.

\paragraph{PIBT-PC inside LaCAM-PC.}
Standalone PIBT-PC follows the original PIBT proposal ordering, while the generator used inside LaCAM-PC follows the one in LaCAM and LaCAM\textsuperscript{*}~\cite{okumura2022lacamsearchbasedalgorithmquick, okumura2023improvinglacamscalableeventually}. Both share the augmented state, the precedence-donation graph, and the progress update. The constrained generator applies donation to LaCAM's dynamic priorities, places unfinished agents first, and orders them lexicographically by donated priority, then by whether the agent is enabled, then by its base priority, then agent identifier. Its candidate ordering additionally applies the two inherited spatial heuristics noted above. These differences determine which successor is proposed first and nothing else.

A low-level constraint-tree node $\Gamma$ fixes the next locations of selected agents. Forced destinations are validated and reserved before unconstrained agents are planned, preventing another agent from claiming them. Inconsistent assignments, including nonadjacent moves, duplicate destinations, and opposing edge swaps, are rejected. PIBT-PC then recursively assigns the remaining agents around the forced moves.

\paragraph{Progress and terminal behavior.}
After constructing a joint move $Q \rightarrow Q'$, both solvers apply the shared progress update. Eligibility is evaluated from the parent progress $\mathbf{k}$ and the event location is taken from the child configuration $Q'$. An event completed on a transition therefore cannot enable another event until a later transition, and at most one event per agent completes on any transition. After completing all events, success requires all agents to occupy their final goals in the end.

\paragraph{Complexity.}
Constructing $\mathcal E_X^{\mathrm{don}}$ requires $O\!\left( |\mathcal A| + \sum_{i \in \mathcal A} |\mathcal U_i(X)|\right)$ time. Since the donation graph is acyclic, propagating priorities takes one topological pass in $O\!\left(|\mathcal A| + |\mathcal E_X^{\mathrm{don}}|\right)$ time, and sorting the motion order costs $O(|\mathcal A| \log|\mathcal A|)$. Precedence donation therefore adds only linear overhead per joint move, leaving the cost of the underlying recursive PIBT construction unchanged.

\subsection{LaCAM-PC and LaCAM\textsuperscript{*}-PC Details}
\label{app:lacam-details}

\paragraph{States and search nodes.}
Search operates on high-level nodes, but state identity is determined by the augmented state $X = (Q, \mathbf{k})$ alone. Agent priorities, parent pointers, constraint-tree position, and path costs belong to the node rather than the state and are excluded from that identity, since the successors of a state and their costs depend only on $X$. Metadata only changes the order of generated successors.

Each high-level node $N$ stores an augmented state $X_N$, a parent pointer, and a persistent low-level constraint tree $\mathcal T_N$. A global state index $\mathcal I$ maps each discovered augmented state to a unique high-level node, so a rediscovered state reuses its existing node and its partially explored constraint tree. The LIFO frontier $\mathcal F$ may hold repeated references to that node, which is how a rediscovered state regains priority for expansion without losing the successors it has already generated.

\paragraph{Persistent successor enumeration.}
At depth $d$, a low-level node $\Gamma$ constrains the next location of the $d$\textsuperscript{th} agent in the precedence-aware agent order, so agents carrying the most donated urgency are constrained first and alternatives to the most consequential assignments are enumerated earliest. Expanding $\Gamma$ first creates one child for every adjacent-or-wait action of that agent, and constrained PIBT-PC then attempts to complete the remaining joint move while respecting the assigned destinations. Because the children already exist, failure of the proposal removes neither the prefix nor any of its descendants. When every agent is constrained, the root-to-leaf assignment uniquely defines a joint move, which is checked directly. Exhausting $\mathcal T_N$ therefore considers every possible joint assignment, while PIBT-PC determines only their generation order.

\paragraph{High-level configuration search.}
LaCAM-PC processes the node at the top of $\mathcal F$ and consumes one low-level node per activation. A node is removed only after its persistent tree is exhausted. Newly discovered states are indexed and pushed onto the frontier. When a previously discovered state is encountered, its existing node is reinserted rather than duplicated. Following LaCAM, the search occasionally restarts from the root instead. Restarting leaves every constraint tree intact and the state index unchanged, so no successor is lost and the exhaustion argument in the main paper is unaffected. Reinsertion may create repeated frontier entries, but the index still holds one node per augmented state.

LaCAM-PC returns when a goal state reaches the top of the frontier, and the resulting parent chain is replayed to recover the joint path and completion times. LaCAM\textsuperscript{*}-PC instead records the goal as incumbent and continues.

\paragraph{Retained graph search.}
LaCAM\textsuperscript{*}-PC retains the directed graph
\[
\mathcal G^{\mathrm S} = \bigl(\mathcal X^{\mathrm S},\mathcal E^{\mathrm S}\bigr),
\]
where $\mathcal X^{\mathrm S}$ contains discovered augmented states and $\mathcal E^{\mathrm S}$ contains discovered valid transitions. Each node stores a path-cost label $g(X)$ and a state-derived heuristic $h(X)$. The frontier remains LIFO rather than being ordered by $f(X) = g(X) + h(X)$.

Whenever an edge $X \rightarrow Y$ is discovered, LaCAM\textsuperscript{*}-PC tests $g(X) + c(X,Y) < g(Y)$.
A strict decrease updates the parent and $g(Y)$, and is propagated through retained outgoing edges. After an incumbent of cost $J_{\mathrm{inc}}$ exists, a node is suspended when $f(X) \geq J_{\mathrm{inc}}$. A suspended node is reinserted if later propagation decreases $g(X)$ below $J_{\mathrm{inc}} - h(X)$. Reinsertion is what keeps pruning compatible with eventual optimality, since a state suspended under one incumbent may still lie on a cheaper path discovered later. Algorithm~\ref{alg:combined-lacam-pc} summarizes both searches.

\begin{algorithm}[!t]
\caption{LaCAM-PC and LaCAM\textsuperscript{*}-PC. Both search over augmented states using constrained PIBT-PC. Lines used only by LaCAM-PC are shown in \textcolor{lacampc}{\textbf{blue}}, and lines used only by LaCAM\textsuperscript{*}-PC in \textcolor{lacamstarpc}{\textbf{magenta}}.}
\label{alg:combined-lacam-pc}
    \begin{algorithmic}[1]
        \Input Initial augmented state $X^0$; \starmod{heuristic $h$}
        \Output A solution or failure

        \State $N_0 \gets \textsc{NewNode}(X^0)$;
           $\mathcal F \gets [N_0]$;
           $\mathcal I[X^0] \gets N_0$
        \State \starmod{$N_0.g \gets 0$; $N_0.h \gets h(X^0)$;
           $N^{\mathrm{goal}} \gets \bot$}

        \While{$\mathcal F \neq \emptyset$ and not interrupted}
            \State $N \gets \operatorname{top}(\mathcal F)$
            \If{$N.X$ is a goal state}
                \State \pcmod{\Return $\textsc{Replay}(N)$}
                \State \starmod{$N^{\mathrm{goal}} \gets N$}
            \EndIf
            \State \starmod{\textbf{if} $N^{\mathrm{goal}} \neq \bot$ and $N.g + N.h \geq N^{\mathrm{goal}}.g$ \textbf{then}
               \Statex \hskip\algorithmicindent\hskip\algorithmicindent $\operatorname{pop}(\mathcal F)$; \textbf{continue}}
            \State \textbf{if} $N.\mathcal T = \emptyset$ \textbf{then} $\operatorname{pop}(\mathcal F)$; \textbf{continue}
            \State $\Gamma \gets N.\mathcal T.\textsc{Pop}()$;
            \State $\textsc{ExpandChildren}(N.\mathcal T, \Gamma, \prec_{N.X})$
            \State $Y \gets \textsc{ConstrainedPIBT-PC}(N.X, \Gamma)$
            \State \textbf{if} $Y = \bot$ \textbf{then continue}
            \If{$Y \in \operatorname{dom}(\mathcal I)$}
                \State $M \gets \mathcal I[Y]$
                \State $\textsc{ReinsertOrRestart}(M, N_0)$
                \State \starmod{$\textsc{RetainAndRelax}(N, M)$}
                \State \textbf{continue}
            \EndIf
            \State $M \gets \textsc{NewNode}(Y, N)$;
               $\mathcal I[Y] \gets M$;
               $\operatorname{push}(\mathcal F, M)$
            \State \starmod{$M.h \gets h(Y)$; $\textsc{RetainAndRelax}(N, M)$}
        \EndWhile

        \State \starmod{\textbf{if} $N^{\mathrm{goal}} \neq \bot$ \textbf{then return} $\textsc{Replay}(N^{\mathrm{goal}})$}
        \State \Return failure
    \end{algorithmic}
\end{algorithm}

Here, $\textsc{ExpandChildren}$ enqueues every action for the next constrained agent before a proposal is attempted. $\textsc{ReinsertOrRestart}$ performs the duplicate reinsertion and occasional root restart inherited from LaCAM. $\textsc{RetainAndRelax}$ inserts the directed edge, sets the child's initial $g$-value and propagates strict decreases through retained outgoing edges. A decreased node is reinserted only when it can still improve the incumbent.

\paragraph{Solution reconstruction.}
LaCAM-PC reconstructs a solution from its parent chain, which never changes once a node is created. LaCAM\textsuperscript{*}-PC instead follows the rewired parent chain and replays every augmented transition using the progress-update rule. Replay must reproduce each stored child state, and the recomputed endpoint sum of loss must equal the
goal node's $g$-value. Completion times are reconstructed during replay rather than stored in nodes, since they depend on the selected parent path and may become stale after rewiring.

\paragraph{Primary configurations.}
Both methods use precedence donation and the same spatial backend. Following their respective upstream implementations, LaCAM-PC enables both spatial heuristics inherited from LaCAM, while LaCAM\textsuperscript{*}-PC enables only one of them. Both use LIFO exploration, seeded randomized constraint ordering, and occasional restarts from the root.

\subsection{Baseline Adaptation}
\label{app:baseline-adaptation}

CBS-PC and PBS-PC were introduced for sum of costs~\cite{mapf-pc-zhang}. We adapt both to the sum-of-loss objective of the main paper while keeping their high-level search unchanged. Their low-level space-time A* search tracks each agent's progress through its goal sequence and charges a unit cost for every transition except a wait at the final goal after the final event has been completed, matching $c_i^t$. A completed agent may therefore leave its final goal, for example to make way for another agent, and return later at additional cost, which gives the baselines the same solution semantics as our methods. High-level node costs sum the agents' losses, so CBS-PC returns a loss-optimal solution whenever it terminates, while PBS-PC remains fast but incomplete and suboptimal.

\section{Theoretical Analysis}
\label{app:proofs}

\subsection{Properties of Precedence Donation}
\label{app:donation-proofs}

\begin{proposition}[Acyclic donation graph]
\label{prop:donation-acyclic}
If $\mathcal G^{\mathrm{eve}}$ is acyclic, then $\mathcal G_X^{\mathrm{don}}$ is acyclic for every augmented state $X$.
\end{proposition}

\begin{proof}
Suppose the donation graph contains a cycle $i_1 \rightarrow i_2 \rightarrow \cdots \rightarrow i_r \rightarrow i_1$. For each donation edge $i_s \rightarrow i_{s+1}$, the active event of $i_s$ has an incomplete predecessor $p_s$ owned by $i_{s+1}$. Because $p_s$ is incomplete, the active event of $i_{s+1}$ occurs no later than $p_s$ in that agent's goal sequence. Hence $\mathcal G^{\mathrm{eve}}$ contains a directed path from the active event of $i_{s+1}$ to $p_s$, followed by the edge from $p_s$ to the active event of $i_s$. Concatenating these paths around the donation cycle produces a directed cycle in $\mathcal G^{\mathrm{eve}}$, contradicting acyclicity. Effective priorities are well defined and can be computed in one topological pass over $\mathcal G_X^{\mathrm{don}}$.
\end{proof}

\begin{proposition}[Enabled recipient of maximal urgency]
\label{prop:enabled-max-priority}
If any event is incomplete, some enabled agent attains the maximum effective priority among unfinished agents.
\end{proposition}

\begin{proof}
Choose an agent with maximal effective priority among unfinished agents. If it is enabled, the claim holds. Otherwise follow one of its outgoing donation edges. Max propagation ensures that the recipient has effective priority at least as high. Since the donation graph is acyclic, the path terminates at an unfinished agent with no outgoing donation edge. Its active event has no incomplete predecessor, so it is enabled and has maximal effective priority.
\end{proof}

This result explains the role of the enablement tie-break. When several agents share the same donated priority, PIBT-PC processes an enabled agent before one that is still blocked, so inherited urgency reaches an agent that can currently make progress. It does not make standalone PIBT-PC complete on arbitrary maps, since spatial incompleteness remains inherited from online PIBT and motivates LaCAM-PC.

\subsection{Soundness and Completeness of LaCAM-PC}
\label{app:lacam-completeness}

\begin{lemma}[State sufficiency]
\label{lem:state-sufficiency}
For a fixed MAPF-PC instance, $(Q, \mathbf{k})$ determines the active events, their enabled status, the valid successors, the transition costs, and the goal.
\end{lemma}

\begin{proof}
The completed-event set is $\mathcal C(\mathbf{k})$. Active events and their enabled status follow from this set and the fixed event graph. Given a candidate next configuration $Q'$, the parent-state progress rule uniquely determines $\mathbf{k}'$. The sum-of-loss edge cost depends only on whether each final event is already complete in $\mathbf{k}$ and whether the agent rests at its final location. The goal test also depends only on $(Q, \mathbf{k})$. No completion time is required for future transitions.
\end{proof}

\begin{lemma}[Successor coverage]
\label{lem:successor-coverage}
For every augmented state $X$, exhaustive expansion of its low-level constraint tree considers every valid one-step successor of $X$.
\end{lemma}

\begin{proof}
Each level of the constraint tree assigns a next location to one additional agent from its finite move set, so a full-depth root-to-leaf path specifies one joint move and every assignment appears at one leaf. Full assignments are checked directly for motion validity, collisions, and the progress update, so a legal move cannot be excluded by failure of the PIBT-PC completion. PIBT-PC affects only which partial assignments are explored first.
\end{proof}

\begin{theorem}[Completeness of LaCAM-PC]
\label{thm:lacam-complete}
LaCAM-PC returns a valid solution whenever one exists, and reports exhaustion only when no solution exists in the augmented transition system.
\end{theorem}

\begin{proof}
The augmented state space is finite, with at most $|V|^{|\mathcal A|}\prod_{i\in\mathcal A}(m_i+1)$ states. By Lemma~\ref{lem:successor-coverage}, each state's finite persistent constraint tree enumerates all of its valid successors. The LIFO search leaves a node available until that tree is exhausted, so it resumes the parent's remaining low-level nodes after any descendant search returns. The state index prevents duplicate states without discarding their unexplored successor generators. Hence the search exhausts the reachable augmented graph. By Lemma~\ref{lem:state-sufficiency}, paths in this graph correspond exactly to valid MAPF-PC executions, proving both soundness and completeness.
\end{proof}

\subsection{Admissible Heuristics}
\label{app:heuristic-proofs}

Let $J^*(X)$ denote the minimum remaining sum of loss from augmented state $X$. Recall that $h_{\mathrm{chain}}$ sums, for each agent, the $d^+$ distances from its current position through its remaining ordered goals, with completed agents contributing their distance back to the final goal.

\begin{lemma}[Admissibility of $h_{\mathrm{chain}}$]
\label{lem:chain-admissible}
For every augmented state $X$, $h_{\mathrm{chain}}(X)\leq J^*(X)$.
\end{lemma}

\begin{proof}
For an unfinished agent, any valid continuation must reach its active event and then visit every remaining goal in order. Each leg of this route takes at least its shortest-path distance in transitions, and at least one because an agent completes at most one event per transition. Collisions and precedence can only add delay, so each per-agent bound remains valid in the presence of the others, and the objective is additive across agents.
\end{proof}

\begin{theorem}[Admissibility of $h_{\mathrm{STN}}$]
\label{thm:stn-admissible}
For every augmented state $X$, $h_{\mathrm{STN}}(X)\leq J^*(X)$.
\end{theorem}

\begin{proof}
Consider an arbitrary valid continuation from $X$, and let $\tau(e)$ be the number of future transitions until incomplete event $e$ completes. Unit-time motion gives the active-event and consecutive-goal travel constraints, and strict precedence gives $\tau(v) \geq \tau(u)+1$ for every residual edge $(u, v)$. The actual completion-time vector is therefore feasible for the residual temporal network, so $\theta_X(e) \leq \tau(e)$ for every incomplete event.

An unfinished agent incurs one unit of loss on every transition through the completion of its final event, so its remaining contribution is at least $\tau(e_i^{m_i})$. A completed agent away from its final goal incurs at least its static return distance. Summing these inequalities gives $h_{\mathrm{STN}}(X) \leq J(\pi)$ for every valid continuation $\pi$, and therefore $h_{\mathrm{STN}}(X) \leq J^*(X)$.
\end{proof}

\begin{theorem}[Dominance]
\label{thm:stn-dominance}
For every augmented state $X$, $h_{\mathrm{chain}}(X) \leq h_{\mathrm{STN}}(X)$. Equality holds when no incomplete external precedence edge strengthens an event-completion bound.
\end{theorem}

\begin{proof}
Consider the residual temporal network with the external-precedence constraints removed. It decomposes into one independent chain per unfinished agent, and unrolling the active-travel and goal-sequence constraints along agent $i$'s remaining chain gives
\[
\theta_X(e_i^{m_i}) = d^+(q_i,\ell_i^{k_i+1}) + \sum_{j=k_i+1}^{m_i-1} d^+(\ell_i^j,\ell_i^{j+1}) = r_i(X).
\]
Completed agents contribute $d(q_i, \ell_i^{m_i})$ in both bounds. The reduced network therefore evaluates to $h_{\mathrm{chain}}(X)$ exactly. Restoring the external-precedence constraints adds lower bounds to a system whose values are earliest feasible times, which cannot decrease any $\theta_X(e)$, so $h_{\mathrm{STN}}(X) \geq h_{\mathrm{chain}}(X)$.
\end{proof}

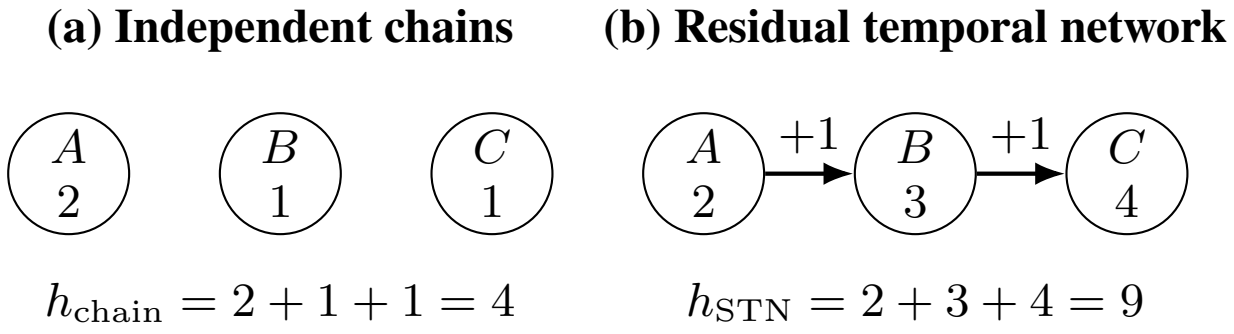
\begin{figure}[t]
\centering
\begin{tikzpicture}[
    event/.style={circle,draw,minimum size=8mm,inner sep=0pt,align=center,font=\small},
    arr/.style={-{Latex[length=2mm]},thick},
    lab/.style={font=\small},
    title/.style={font=\small\bfseries}
]
\begin{scope}
\node[title] at (1.4,1.75) {(a) Independent chains};
\node[event] (a1) at (0,0.8) {$A$\\$2$};
\node[event] (b1) at (1.4,0.8) {$B$\\$1$};
\node[event] (c1) at (2.8,0.8) {$C$\\$1$};
\node[lab] at (1.4,-0.05) {$h_{\mathrm{chain}}=2+1+1=4$};
\end{scope}
\begin{scope}[xshift=4.2cm]
\node[title] at (1.4,1.75) {(b) Residual temporal network};
\node[event] (a2) at (0,0.8) {$A$\\$2$};
\node[event] (b2) at (1.4,0.8) {$B$\\$3$};
\node[event] (c2) at (2.8,0.8) {$C$\\$4$};
\draw[arr] (a2) -- node[above,lab] {$+1$} (b2);
\draw[arr] (b2) -- node[above,lab] {$+1$} (c2);
\node[lab] at (1.4,-0.05) {$h_{\mathrm{STN}}=2+3+4=9$};
\end{scope}
\end{tikzpicture}
\caption{Remaining-chain and residual-STN bounds on a three-agent example. The
number inside each event is its earliest completion time under the corresponding relaxation. Strict precedence propagates delay across agents and strengthens the lower bound on sum of loss.}
\label{fig:stn-example}
\end{figure}

\paragraph{Illustrative example.}
Figure~\ref{fig:stn-example} shows why precedence propagation strengthens the independent-chain bound. Three agents have spatial lower bounds $2$, $1$, and $1$ to their final events, so without cross-agent propagation $h_{\mathrm{chain}} = 4$. With strict precedences $A \rightarrow B \rightarrow C$, the earliest completion bounds become $2$, $3$, and $4$, giving $h_{\mathrm{STN}} = 9$. The additional five units are not double counted, because sum of loss charges each agent separately while its final event remains incomplete.

\subsection{Eventual Optimality of LaCAM\textsuperscript{*}-PC}
\label{app:eventual-optimality}

LaCAM\textsuperscript{*}-PC retains every discovered valid transition with its nonnegative cost. Whenever a new edge yields a lower cost to a state, that state's parent and $g$-value are updated and the decrease is propagated through retained outgoing edges.

\begin{lemma}[Shortest paths in the discovered graph]
\label{lem:discovered-shortest}
After each completed relaxation cascade, every finite $g(X)$ equals the shortest known root-to-$X$ cost in the currently discovered graph, and the parent chain realizes that cost.
\end{lemma}

\begin{proof}
The claim holds initially at the root. Edge insertion followed by repeated strict relaxations is ordinary nonnegative shortest-path propagation over the retained graph. Propagation terminates when no edge can improve its child, which is the Bellman optimality condition on the discovered graph.
\end{proof}

\begin{theorem}[Eventual optimality]
\label{thm:eventual-optimality}
Without time or memory limits, LaCAM\textsuperscript{*}-PC returns an optimal sum-of-loss solution whenever one exists.
\end{theorem}

\begin{proof}
Let $X^0, \ldots, X^T$ be the states of an optimal solution with cost $J^*$ that first reaches the goal state at $X^T$, and let $g^*(X^t)$ be the cost of its prefix ending at $X^t$. By Lemma~\ref{lem:state-sufficiency}, the remaining suffix is a valid continuation from $X^t$, so $J^*(X^t) \leq J^* - g^*(X^t)$. Suppose the search ends with incumbent cost $J_{\mathrm{inc}} > J^*$, where $J_{\mathrm{inc}} = \infty$ without an incumbent. The incumbent cost never increases, so this inequality holds throughout the run. Let $t$ be the largest index such that $g(X^t) \leq g^*(X^t)$ at some point, which exists because $g(X^0) = 0$. If $t = T$, the unique goal state attains cost at most $J^*$ and is either the incumbent or still on the frontier, where it becomes the incumbent once it reaches the top, a contradiction. Otherwise, since $g$-values never increase, admissibility gives $f(X^t) \leq g^*(X^t) + J^*(X^t) \leq J^* < J_{\mathrm{inc}}$ from then on. Hence $X^t$ is reinserted if it was suspended and is never suspended again, so its constraint tree is eventually exhausted. By Lemma~\ref{lem:successor-coverage}, this discovers the edge to $X^{t+1}$, and Lemma~\ref{lem:discovered-shortest} gives $g(X^{t+1}) \leq g^*(X^{t+1})$, contradicting the choice of $t$. The search terminates because the augmented state space and constraint trees are finite and costs are nonnegative integers.
\end{proof}

\section{Benchmark Construction}
\label{app:benchmark}

The benchmark contains 5,200 fixed-assignment MAPF-PC instances over fourteen
four-connected MovingAI maps~\cite{mapf_benchmarks}. All instances are generated independently of solver outcomes.

\subsection{Maps and Common Generation}
\label{app:benchmark-general}

Table~\ref{tab:appendix-maps} lists the maps. Starts and final goals are sampled directly from the largest connected free-space component, while MovingAI scenario data supplies the target distribution of start-to-goal distances. Intermediate goals are sampled in the same component, with every consecutive single-agent segment required to be reachable. Start vertices are pairwise distinct, as are the final goal locations, and consecutive goals of one agent are distinct.

Within-agent event order is fixed by the assigned goal sequences. External precedence edges connect events of different agents and are added only in a direction consistent with a global topological order. The resulting combined event graph is therefore acyclic. The generation procedure is deterministic and does not filter instances according to solver success.

\begin{table}[!t]
\centering
\setlength{\tabcolsep}{4pt}
\definecolor{rowgray}{gray}{0.93}
\caption{Maps used in the benchmark, with size and the number of free vertices in the largest connected component.}
\label{tab:appendix-maps}
    \begin{tabular}{@{}clrr@{}}
    \toprule
    & Map & Size & Free \\
    \midrule
    \multicolumn{4}{@{}l}{\itshape Open} \\
    \raisebox{-.4\height}{\includegraphics[width=10mm]{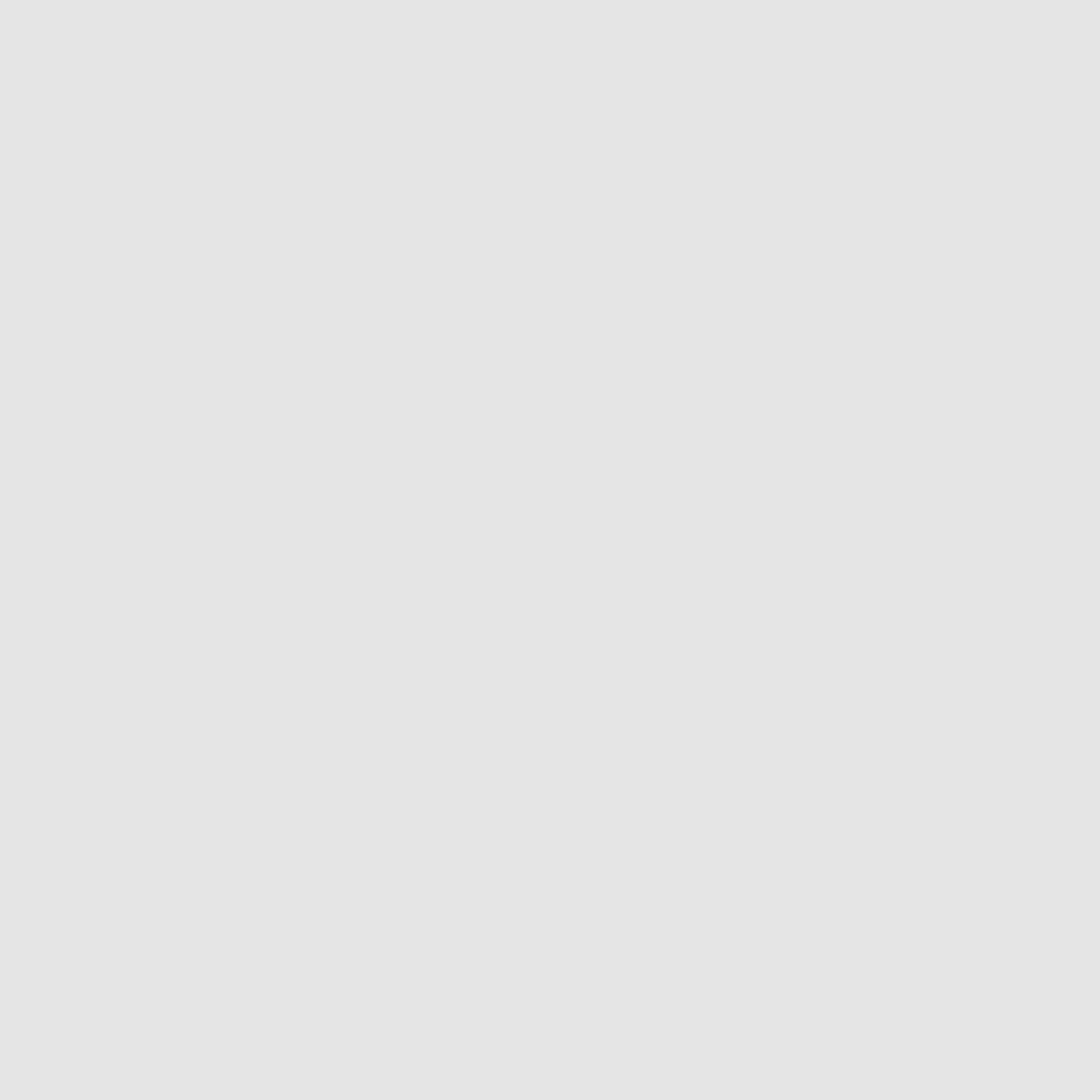}}
      & empty-32-32 & $32\times32$ & 1{,}024 \\
    \raisebox{-.4\height}{\includegraphics[width=10mm]{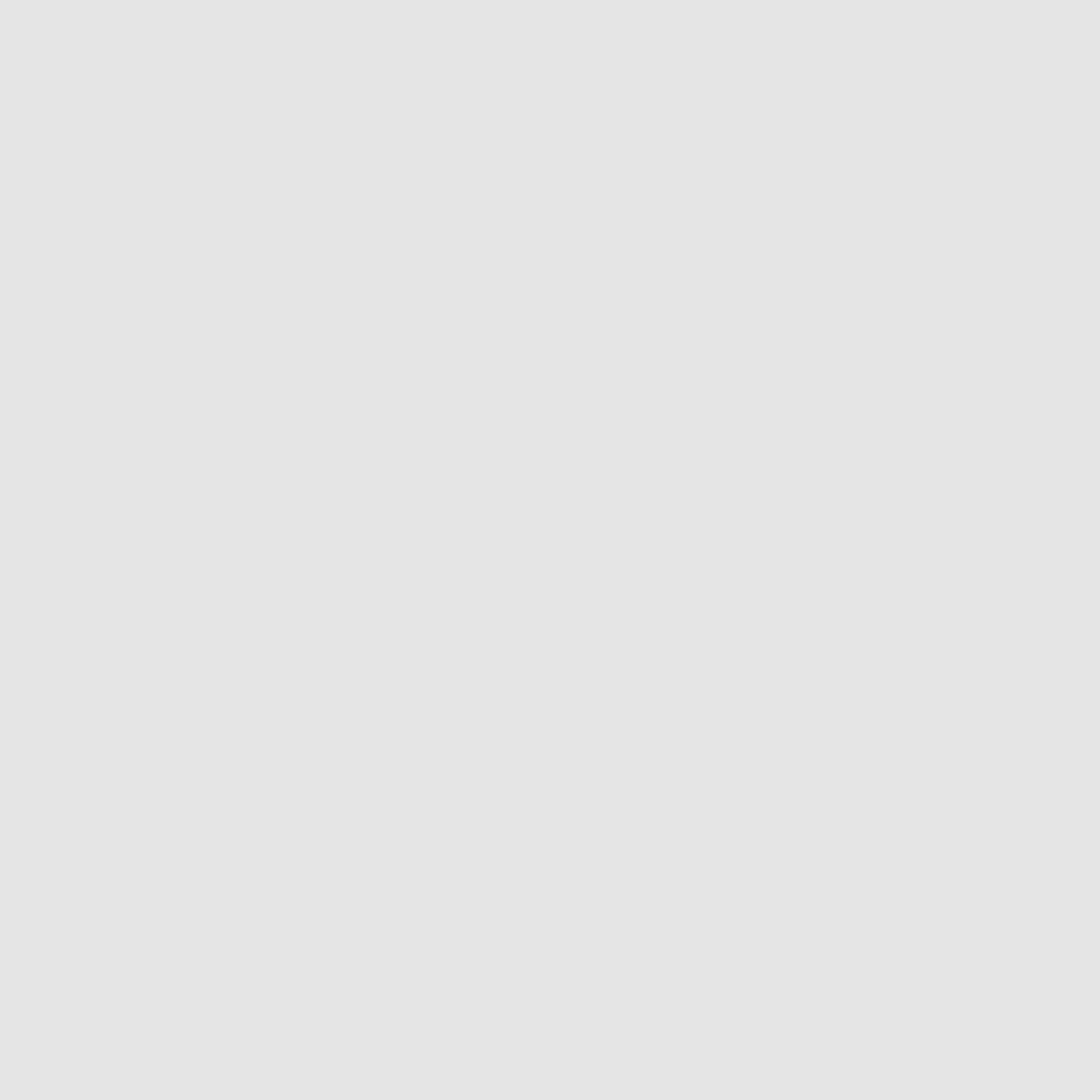}}
      & empty-48-48 & $48\times48$ & 2{,}304 \\
    \addlinespace[2pt]
    \multicolumn{4}{@{}l}{\itshape Random} \\
    \cellcolor{rowgray}\raisebox{-.4\height}{\includegraphics[width=10mm]{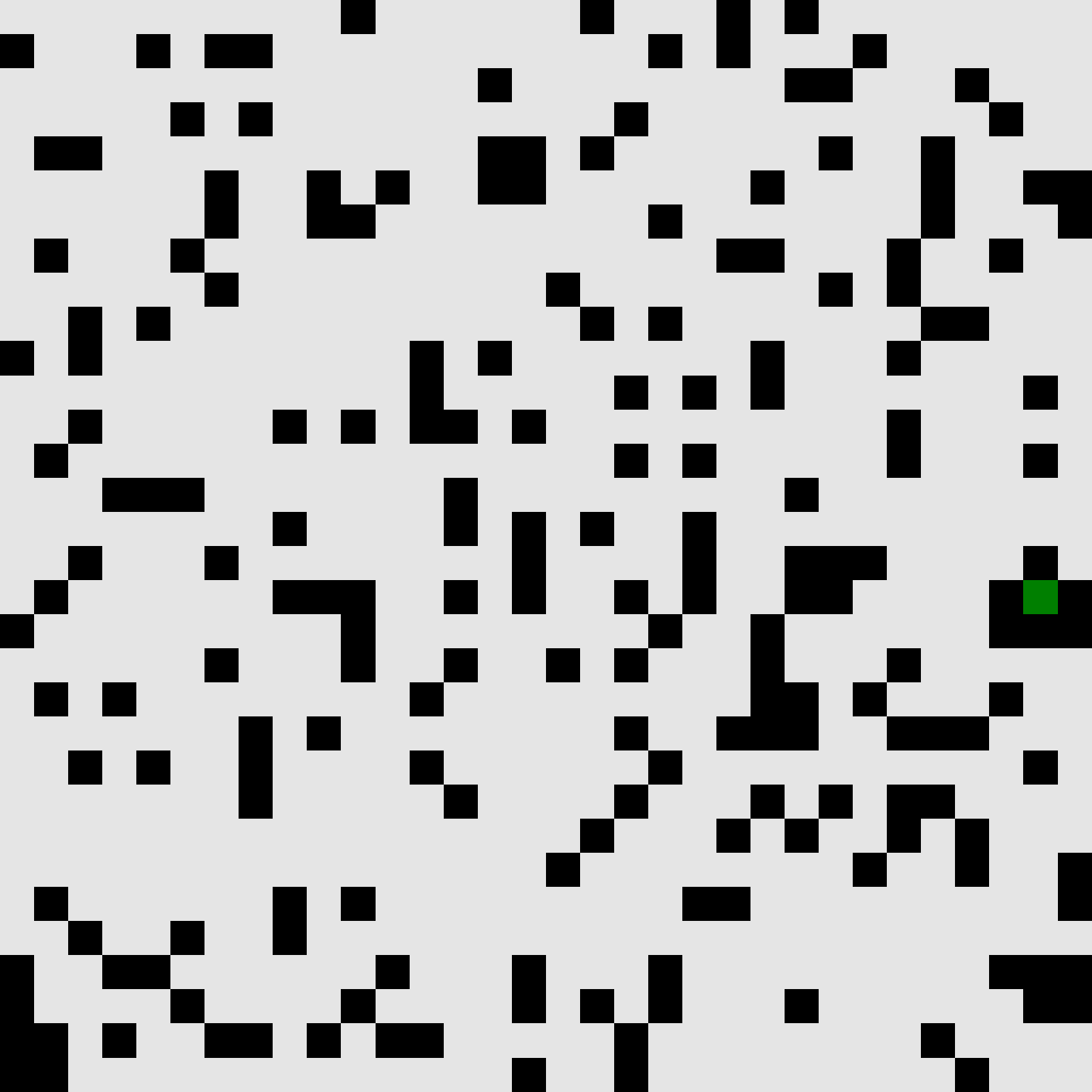}}
      & \cellcolor{rowgray}random-32-32-20 & \cellcolor{rowgray}$32\times32$ & \cellcolor{rowgray}819 \\
    \cellcolor{rowgray}\raisebox{-.4\height}{\includegraphics[width=10mm]{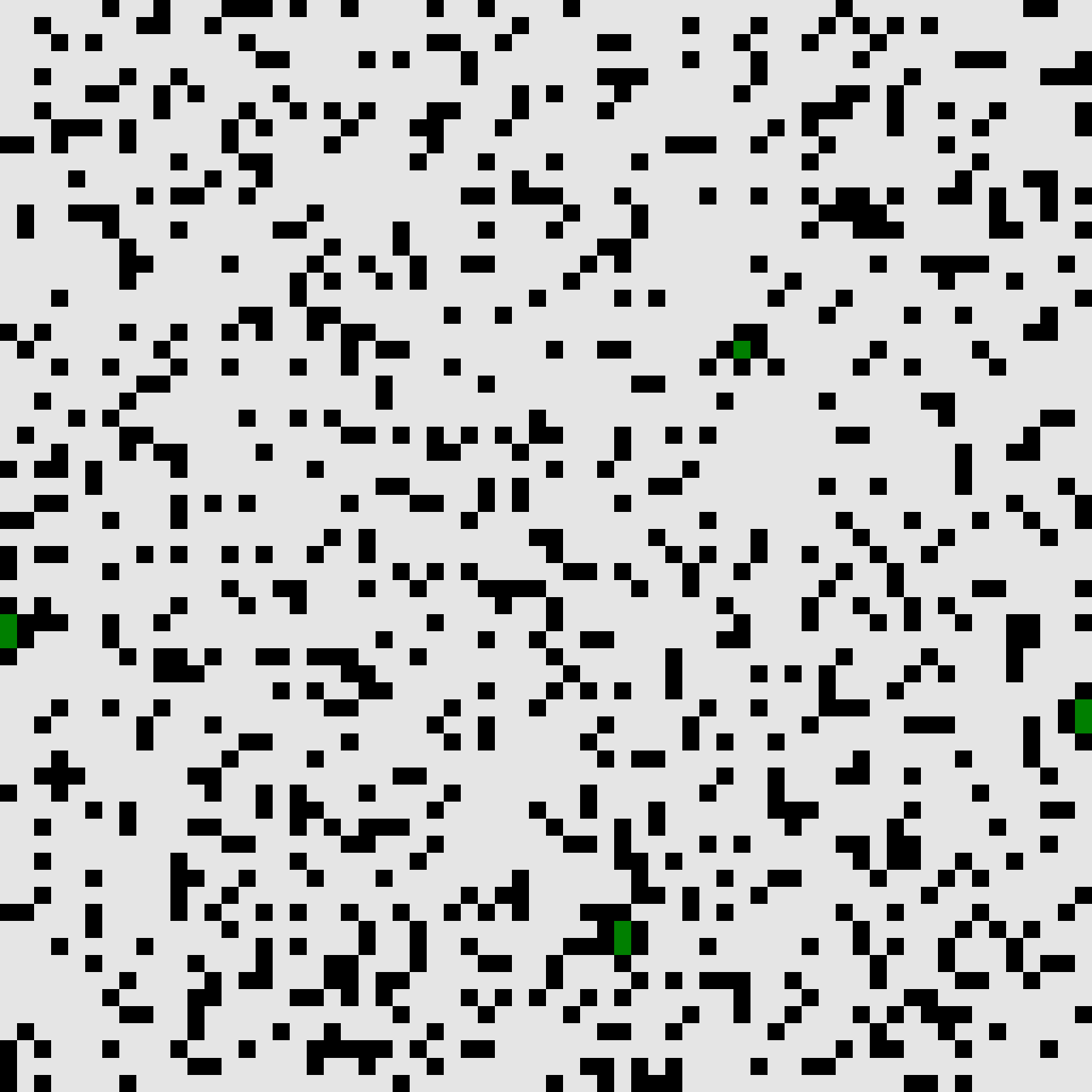}}
      & \cellcolor{rowgray}random-64-64-20 & \cellcolor{rowgray}$64\times64$ & \cellcolor{rowgray}3{,}270 \\
    \addlinespace[2pt]
    \multicolumn{4}{@{}l}{\itshape Rooms} \\
    \raisebox{-.4\height}{\includegraphics[width=10mm]{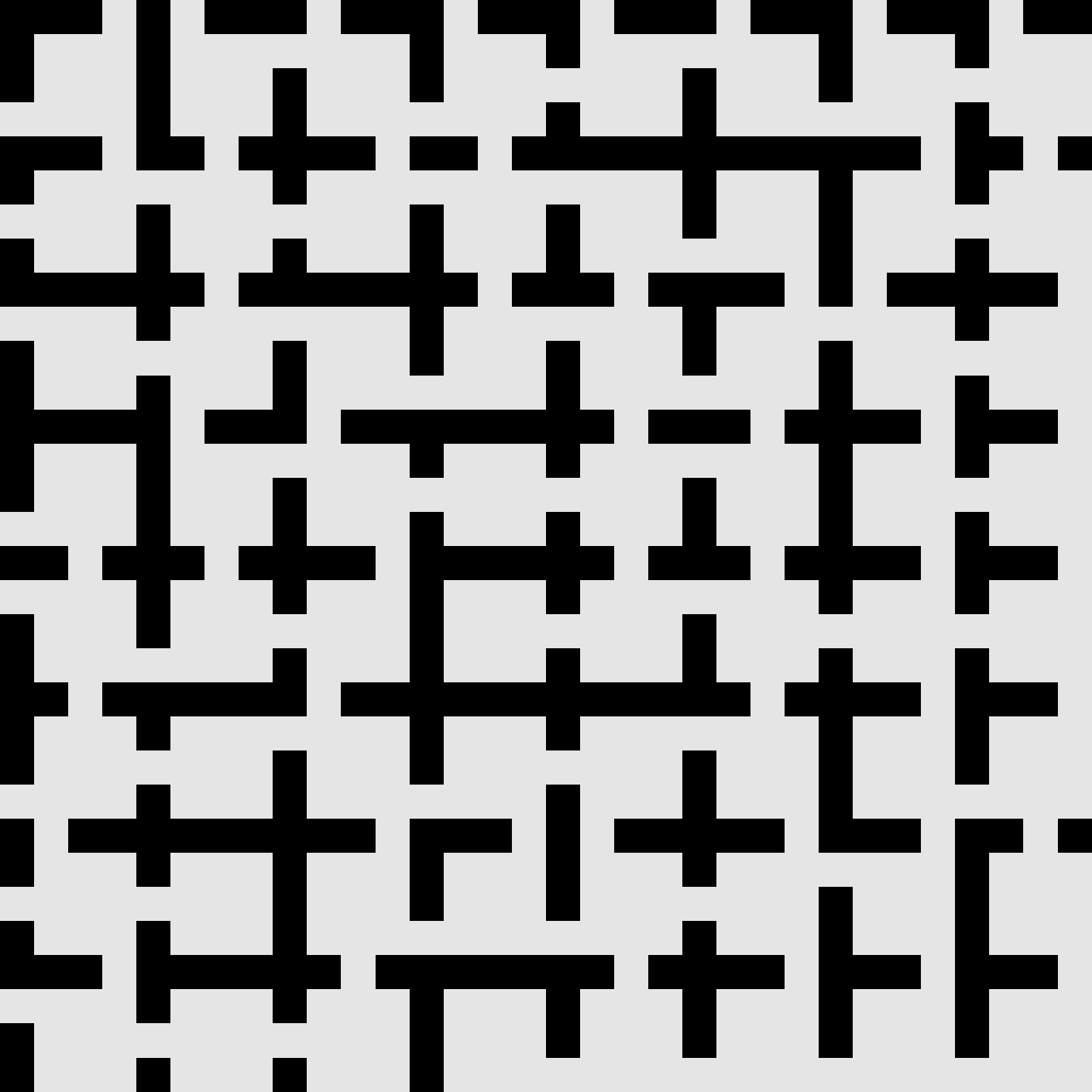}}
      & room-32-32-4 & $32\times32$ & 682 \\
    \raisebox{-.4\height}{\includegraphics[width=10mm]{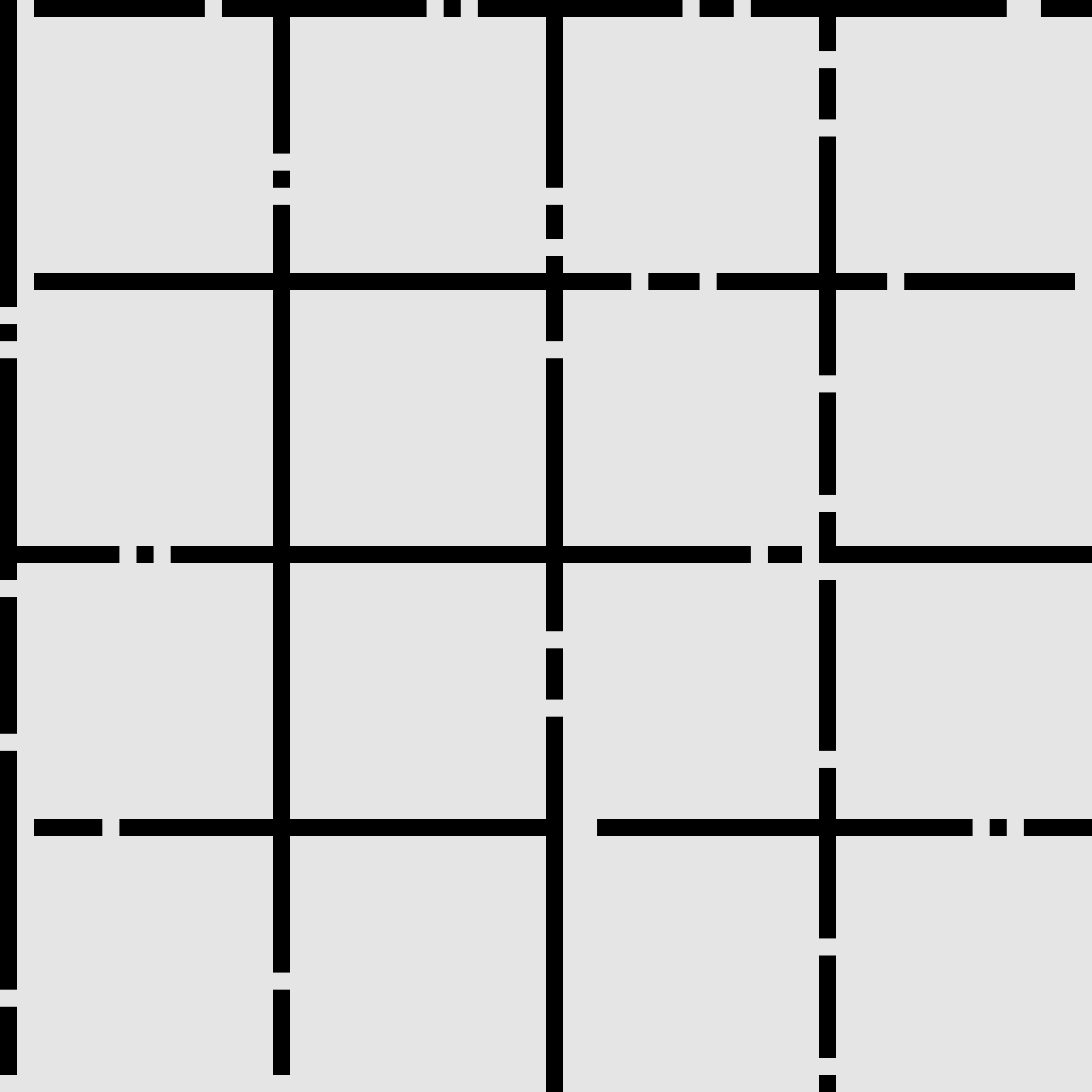}}
      & room-64-64-16 & $64\times64$ & 3{,}646 \\
    \addlinespace[2pt]
    \multicolumn{4}{@{}l}{\itshape Mazes} \\
    \cellcolor{rowgray}\raisebox{-.4\height}{\includegraphics[width=10mm]{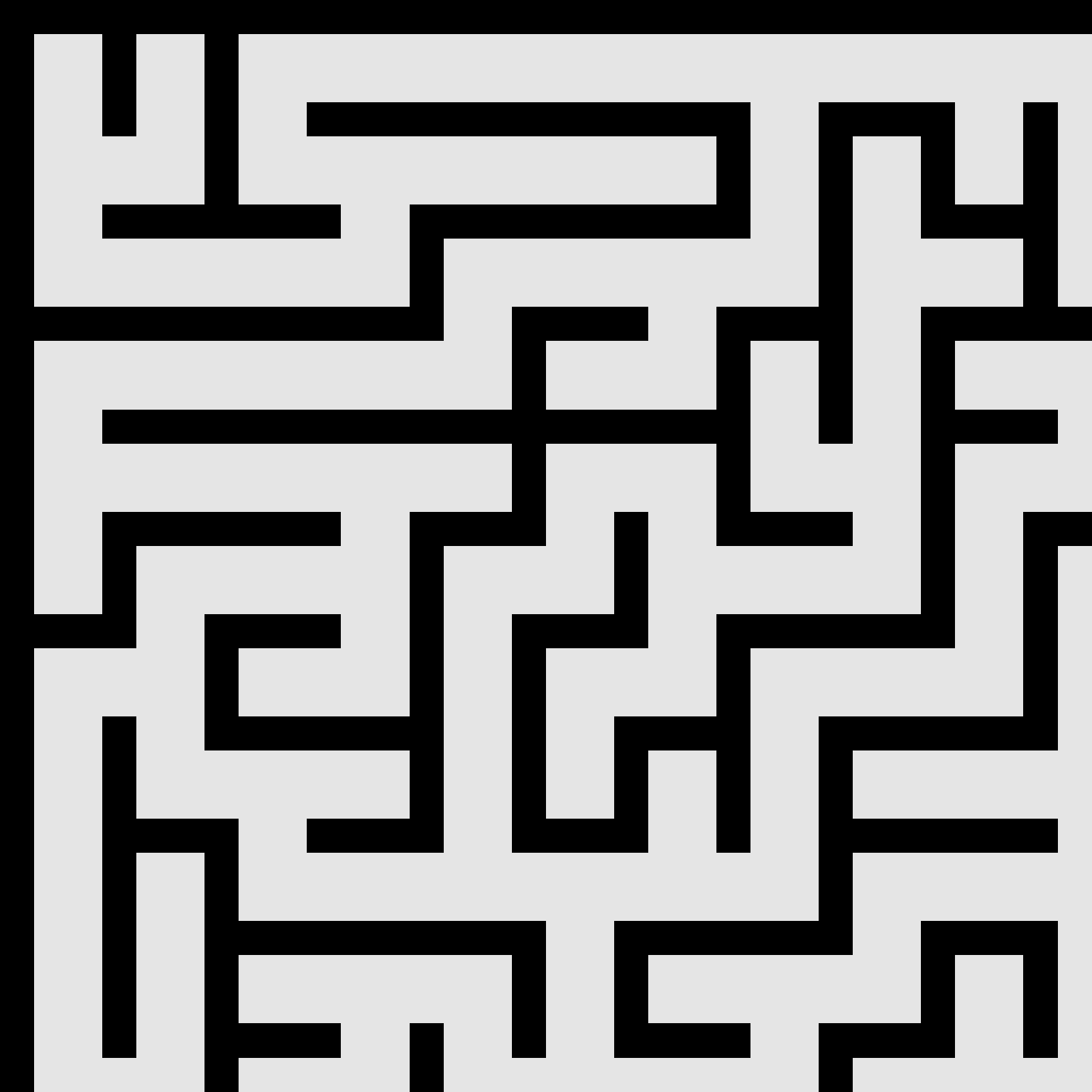}}
      & \cellcolor{rowgray}maze-32-32-2 & \cellcolor{rowgray}$32\times32$ & \cellcolor{rowgray}666 \\
    \cellcolor{rowgray}\raisebox{-.4\height}{\includegraphics[width=10mm]{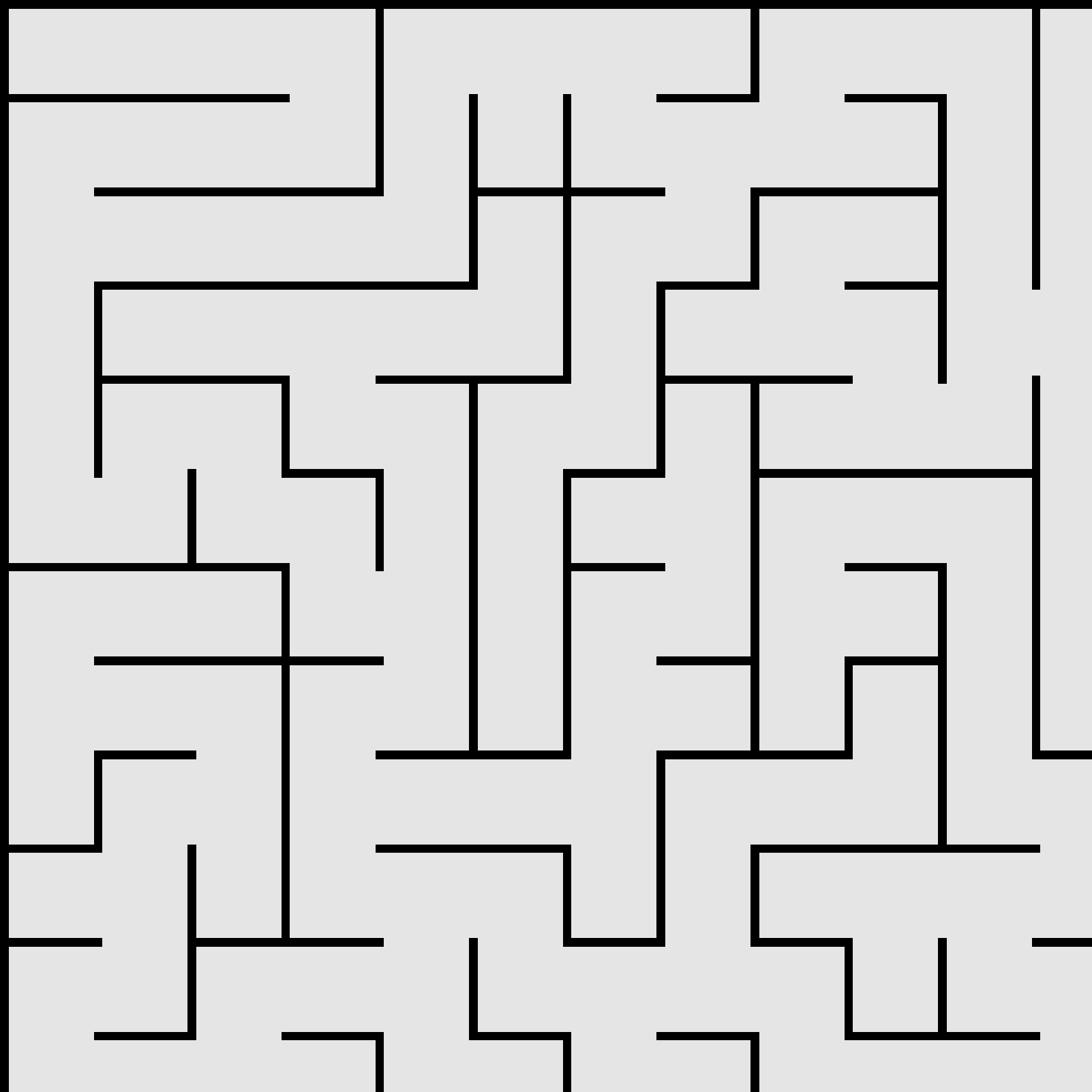}}
      & \cellcolor{rowgray}maze-128-128-10 & \cellcolor{rowgray}$128\times128$ & \cellcolor{rowgray}14{,}818 \\
    \addlinespace[2pt]
    \multicolumn{4}{@{}l}{\itshape Warehouse} \\
    \raisebox{-.4\height}{\includegraphics[width=10mm]{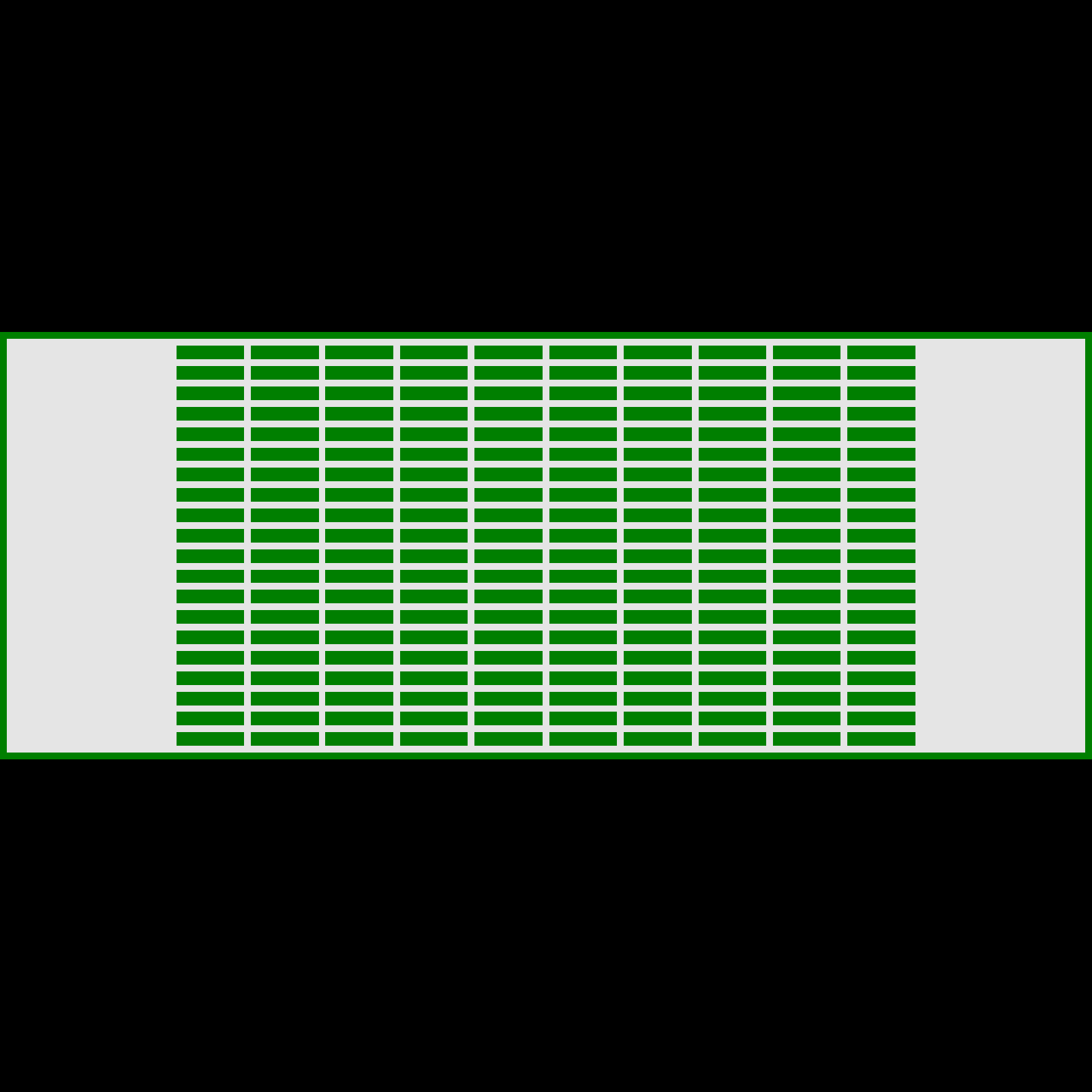}}
      & warehouse-10-20-10-2-1 & $161\times63$ & 5{,}699 \\
    \raisebox{-.4\height}{\includegraphics[width=10mm]{Figures/warehouse-20-40-10-2-2.pdf}}
      & warehouse-20-40-10-2-2 & $340\times164$ & 38{,}756 \\
    \addlinespace[2pt]
    \multicolumn{4}{@{}l}{\itshape Game} \\
    \cellcolor{rowgray}\raisebox{-.4\height}{\includegraphics[width=10mm]{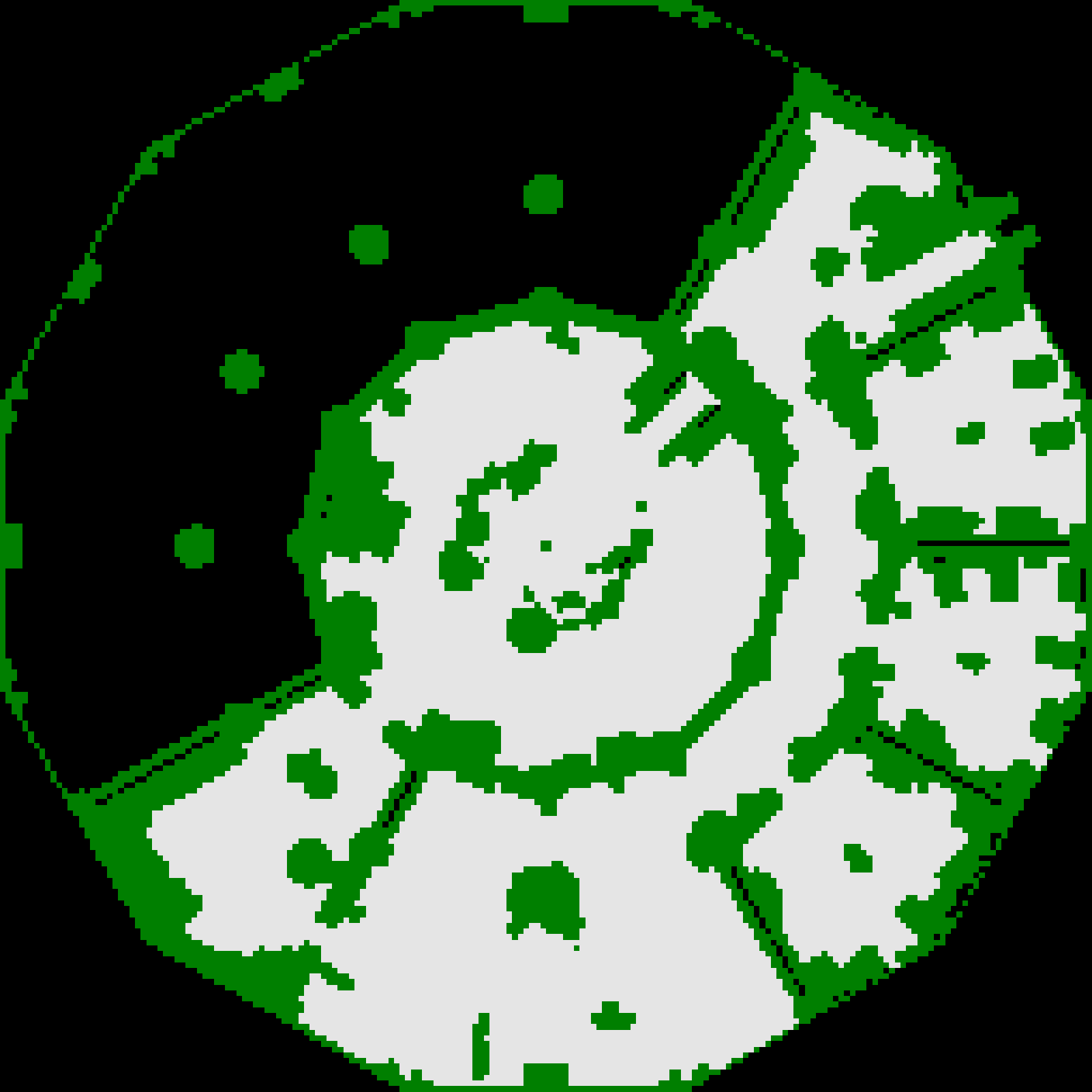}}
      & \cellcolor{rowgray}ost003d & \cellcolor{rowgray}$194\times194$ & \cellcolor{rowgray}13{,}214 \\
    \cellcolor{rowgray}\raisebox{-.4\height}{\includegraphics[width=10mm]{Figures/orz900d.pdf}}
      & \cellcolor{rowgray}orz900d & \cellcolor{rowgray}$1491\times656$ & \cellcolor{rowgray}96{,}603 \\
    \cellcolor{rowgray}\raisebox{-.4\height}{\includegraphics[width=10mm]{Figures/brc202d.pdf}}
      & \cellcolor{rowgray}brc202d & \cellcolor{rowgray}$530\times481$ & \cellcolor{rowgray}43{,}151 \\
    \addlinespace[2pt]
    \multicolumn{4}{@{}l}{\itshape City} \\
    \raisebox{-.4\height}{\includegraphics[width=10mm]{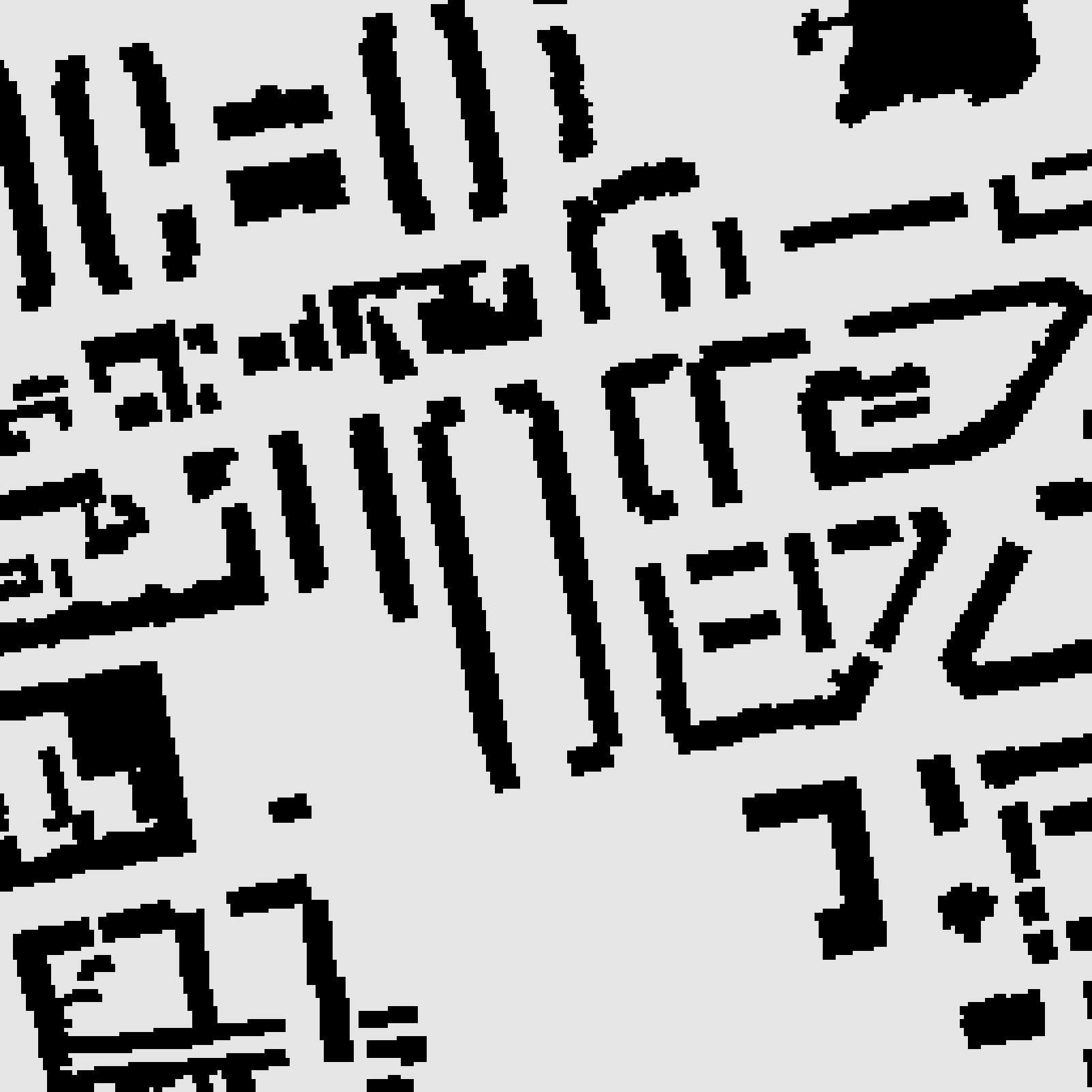}}
      & Berlin\_1\_256 & $256\times256$ & 46{,}880 \\
    \bottomrule
    \end{tabular}
\end{table}

\subsection{Standard-Scale Conditions}
\label{app:benchmark-standard}

The controlled agent sweep uses random-32-32-20 and warehouse-10-20-10-2-1. It fixes 200 goal events and 120 external precedences while varying the number of agents in $\{30, 40, 50, 60, 70, 80, 90, 100\}$. The controlled precedence sweep fixes 60 agents and 200 events while varying the number of external precedences in $\{80, 120, 160, 200, 240, 280\}$. Each condition contains 50 instances. The two sweeps share the condition with 60 agents and 120 external precedences, giving 1,300 unique instances.

The broader conditions contain
\[
    \begin{aligned}
        &
        12\ \text{maps} \times
        3\ \text{loads} \times
        3\ \text{goal counts} \\
        & \quad \times\
        3\ \text{precedence ratios} \times
        10\ \text{seeds}
        = 3{,}240
    \end{aligned}
\]
instances over the twelve standard-scale maps. Agents carry one, four or eight goals, and
\[
    \rho = \frac{|\mathcal P_{\mathrm{ext}}|}{\sum_{i \in \mathcal A} m_i} \in\{0, 0.25, 1\}.
\]
The $\rho = 0$ cases retain within-agent goal ordering but contain no external
precedence. With one goal per agent, these cases are classical MAPF instances under the sum-of-loss and terminal conditions used in this paper. Table~\ref{tab:appendix-loads} lists the three agent loads per map, which scale with free space up to a cap of 1,000 agents.

\begin{table}[t]
\centering
\caption{Low, medium, and high agent loads in the broader conditions benchmark.}
\label{tab:appendix-loads}
    \begin{tabular}{@{}lrrr@{}}
    \toprule
    Map & Low & Medium & High \\
    \midrule
    \texttt{empty-32-32}       & 26  & 51  & 102 \\
    \texttt{empty-48-48}       & 58  & 115 & 230 \\
    \texttt{random-32-32-20}   & 20  & 41  & 82 \\
    \texttt{random-64-64-20}   & 82  & 164 & 327 \\
    \texttt{room-32-32-4}      & 17  & 34  & 68 \\
    \texttt{room-64-64-16}     & 91  & 182 & 365 \\
    \texttt{maze-32-32-2}      & 17  & 33  & 67 \\
    \texttt{maze-128-128-10}   & 250 & 500 & 1000 \\
    \texttt{warehouse-10-20-10-2-1} & 142 & 285 & 570 \\
    \texttt{warehouse-20-40-10-2-2} & 250 & 500 & 1000 \\
    \texttt{ost003d}           & 250 & 500 & 1000 \\
    \texttt{Berlin\_1\_256}    & 250 & 500 & 1000 \\
    \bottomrule
    \end{tabular}
\end{table}

\subsection{Precedence-Structure Conditions}
\label{app:benchmark-structure}

The structure study contains 480 instances over four maps, using medium and high agent loads, four or eight goals per agent, and five seeds. This gives $4 \times 2 \times 2 \times 5 = 80$ base conditions. The maps are random-64-64-20, room-64-64-16, maze-128-128-10, and warehouse-20-40-10-2-2.

For each base condition, five variants share the same map, starts, event locations, goal sequences, and number of effective external precedences, differing only in how those precedences are organized. Effective edges are counted after removing transitively implied edges from the combined event
graph, and every variant uses an effective ratio of $\rho = 0.5$. This yields $80 \times 5 = 400$ instances, which
Table~\ref{tab:appendix-precedence-families} summarizes by pattern.

The remaining 80 instances are spatially coupled. These modify both goal placement and precedence placement, including shared intermediate locations, terminal locations reused as another agent's intermediate goal, and dependencies near bottlenecks. They are reported separately because both geometry and precedence structure change.

\begin{table}[t]
\centering
\caption{Controlled precedence structures. Each glyph shows the characteristic
shape of the family's dependency graph over goal events.}
\label{tab:appendix-precedence-families}
\tikzset{
  ev/.style={circle, draw=black!70, fill=black!5, inner sep=0pt,
             minimum size=2.2mm},
  dep/.style={-{Latex[length=0.9mm]}, draw=black!55, line width=0.3pt}
}
\setlength{\tabcolsep}{3pt}
    \begin{tabularx}{\columnwidth}{@{}lcX@{}}
    \toprule
    Family & Shape & Coordination pattern \\
    \midrule
    Layered &
    \begin{tikzpicture}[x=3.4mm, y=3mm, baseline=-0.6ex]
      \foreach \c in {0,1,2}{
        \foreach \r in {0,1}{ \node[ev] (n\c\r) at (\c,\r) {}; }}
      \foreach \c [evaluate=\c as \d using int(\c+1)] in {0,1}{
        \foreach \r in {0,1}{ \foreach \s in {0,1}{
          \draw[dep] (n\c\r) -- (n\d\s); }}}
    \end{tikzpicture} &
    Parallel work within staged workflows \\
    \addlinespace[3pt]
    Serial Chain &
    \begin{tikzpicture}[x=2.6mm, y=3mm, baseline=-0.6ex]
      \foreach \c in {0,...,4}{ \node[ev] (s\c) at (\c,0.5) {}; }
      \foreach \c [evaluate=\c as \d using int(\c+1)] in {0,...,3}{
        \draw[dep] (s\c) -- (s\d); }
      \node[ev] at (1.5,1.4) {};
    \end{tikzpicture} &
    Sequential handoffs and long critical paths \\
    \addlinespace[3pt]
    Fork-join &
    \begin{tikzpicture}[x=4.4mm, y=3mm, baseline=-0.6ex]
      \node[ev] (a) at (0,1) {};
      \foreach \r in {0,1,2}{ \node[ev] (m\r) at (1,\r) {}; }
      \node[ev] (b) at (2,1) {};
      \foreach \r in {0,1,2}{
        \draw[dep] (a) -- (m\r); \draw[dep] (m\r) -- (b); }
    \end{tikzpicture} &
    Parallel subtasks that later synchronize \\
    \addlinespace[3pt]
    Barrier &
    \begin{tikzpicture}[x=5mm, y=2.6mm, baseline=-0.6ex]
      \foreach \r in {0,1,2}{
        \node[ev] (p\r) at (0,\r) {};
        \node[ev] (q\r) at (1,\r) {}; }
      \foreach \r in {0,1,2}{ \foreach \s in {0,1,2}{
        \draw[dep] (p\r) -- (q\s); }}
    \end{tikzpicture} &
    Wide synchronization fronts between phases \\
    \addlinespace[3pt]
    Hybrid &
    \begin{tikzpicture}[x=3.4mm, y=3mm, baseline=-0.6ex]
      \node[ev] (h0) at (0,0.5) {};
      \node[ev] (h1) at (1,1.2) {};
      \node[ev] (h2) at (1,-0.2) {};
      \node[ev] (h3) at (2,0.5) {};
      \node[ev] (h4) at (3,0.5) {};
      \draw[dep] (h0) -- (h1); \draw[dep] (h0) -- (h2);
      \draw[dep] (h1) -- (h3); \draw[dep] (h2) -- (h3);
      \draw[dep] (h3) -- (h4);
    \end{tikzpicture} &
    Mixed depth, branching, and synchronization \\
    \bottomrule
    \end{tabularx}
\end{table}

Each family stresses a different aspect of precedence reasoning. Layered graphs keep many events simultaneously enabled, so donation is spread across a broad frontier and the search must choose among many equally urgent agents. Serial chain does the opposite, concentrating all urgency on a single critical path, so performance depends on whether donation reaches the one agent whose progress unblocks the rest. Fork-join tests synchronization, since a join cannot complete until every branch does and a solver that neglects the slowest branch stalls the whole structure. Barriers make this global where a wide prerequisite set must clear before any successor becomes enabled, so coverage depends on completing many events with no intermediate reward. Hybrid graphs combine these motifs and are closest to the mixed structure of the broader conditions.

\subsection{Large-Scale Conditions}
\label{app:benchmark-large}

The large-scale population uses warehouse-20-40-10-2-2, orz900d, and brc202d, with
\[
    \begin{gathered}
        |\mathcal A| \in \{2{,}000, 4{,}000, 6{,}000\}, \\
        m_i \in \{1, 2\}, \quad \rho \in \{0.25, 1\}
    \end{gathered}
\]
and five seeds per condition. This gives $3 \times 3 \times 2 \times 2 \times 5 = 180$ instances and up to 12,000 goal events.

\section{Additional Experimental Results}
\label{app:results}

The main paper reports the aggregate trends. This section provides numerical breakdowns and analyses that are not visible in the main figures.

\subsection{Detailed Results Across Maps}
\label{app:all-maps-results}

Figure~\ref{fig:all-maps-scaling} reports success, first-solution time, and loss relative to the lower bound for every standard-scale map. The per-map view resolves three patterns that the family-level heatmap in the main paper aggregates away.

On the two empty maps, all three of our methods solve at least 88\% of the instances at every load. On random-32-32-20, random-64-64-20, both room maps, and maze-32-32-2, PIBT-PC degrades as load increases and solves between 17\% and 62\% of the instances at the highest load, whereas LaCAM\textsuperscript{*}-PC solves at least 78\% at every load. LaCAM-PC trails LaCAM\textsuperscript{*}-PC by up to 12 points on these maps. On warehouse-10-20-10-2-1, PIBT-PC solves 7\% of the instances at the lowest load and none at higher loads, while the LaCAM variants solve between 67\% and 99\%. On maze-128-128-10, warehouse-20-40-10-2-2, ost003d, and Berlin\_1\_256, PIBT-PC solves the most instances at the lowest load, and the LaCAM variants match or exceed it at the highest load. First-solution time also grows most with agent count on these maps. At the highest load on maze-128-128-10, warehouse-20-40-10-2-2, and Berlin\_1\_256, PIBT-PC and LaCAM-PC take a median of 8.6 to 10.7 seconds, roughly a third of the 30\,s search budget, while LaCAM\textsuperscript{*}-PC takes 3.5 to 4.3 seconds. The median normalized loss of the LaCAM variants lies between 1.04 and 2.54 in every condition and is lowest on the larger maps. Where PBS-PC succeeds, it records lower normalized loss in every condition but one, as it is conditioned on the smaller and generally easier set of instances that it solves.

\begin{figure}[t]
    \centering
    \includegraphics[width=\linewidth]{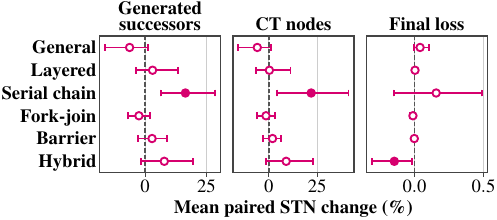}
    \caption{Topology-dependent effects of the residual-STN heuristic. Points show mean paired percentage changes from $h_{\mathrm{chain}}$ to $h_{\mathrm{STN}}$. Filled markers indicate intervals that exclude zero. \emph{General} shows instances from the broader conditions. Negative values favor the STN variant.}
    \label{fig:stn-family}
\end{figure}

\begin{figure*}[t]
    \centering
    \includegraphics[width=\textwidth]{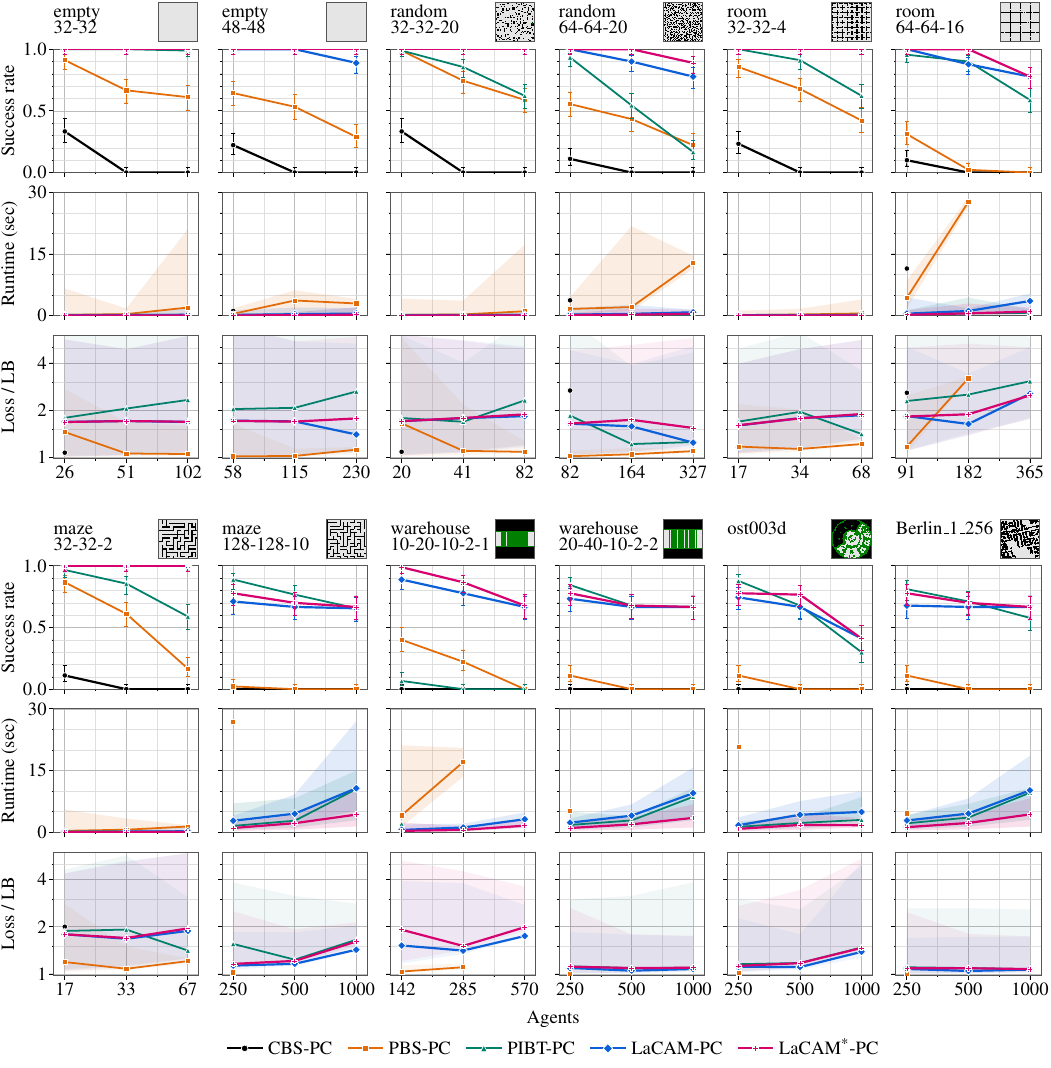}
    \caption{\textbf{Broader conditions scaling on the standard-scale benchmark.} Each column corresponds to one map, and the three points show its low, medium, and high agent loads. Each point aggregates 90 instances spanning three goal counts, three precedence ratios, and ten seeds. From top to bottom, rows show success rate, median time to the first solution, and median final sum of loss normalized by the admissible lower bound $h_{\mathrm{chain}}(X^0)$. Shaded regions show the interquartile range over successful runs. All methods use a 30\,s search limit. Runtime and loss statistics are success-only and therefore disappear when a method solves no instances. The loss axis is logarithmic, and the clipped marker denotes a median above the displayed range.}
    \label{fig:all-maps-scaling}
\end{figure*}

\subsection{Large-Scale Performance Details}
\label{app:large-results}

\begin{table}[t]
\centering
\small
\setlength{\tabcolsep}{4pt}
\caption{Large-scale outcomes and memory use over 180 runs per method.}
\label{tab:appendix-stress-resources}
\begin{tabular}{@{}lrrrrrr@{}}
\toprule
& & \multicolumn{3}{c}{Termination} & \multicolumn{2}{c}{Memory (GiB)} \\
\cmidrule(lr){3-5} \cmidrule(lr){6-7}
Method & Solved & Time & Memory & Steps & Median & Max \\
\midrule
PIBT-PC       & 51 & 117 & 0  & 12 & 0.98 & 4.63 \\
LaCAM-PC      & 58 & 122 & 0  & 0  & 1.00 & 4.41 \\
LaCAM\textsuperscript{*}-PC  & 56 & 124 & 0  & 0  & 2.25 & 7.84 \\
PBS-PC        & 0  & 112 & 68 & 0  & 6.96 & 12.03 \\
\bottomrule
\end{tabular}
\end{table}

Table~\ref{tab:appendix-stress-resources} separates checked coverage from the resource boundary. The failure modes differ by method. PBS-PC exhausts the 12~GiB limit on 68 of its 180 runs and the time budget on the remaining 112, and its median footprint is roughly seven times that of LaCAM-PC and three times that of LaCAM\textsuperscript{*}-PC. PIBT-PC is the only method to exhaust the step horizon. Both LaCAM variants fail only on time, indicating that the search remains within memory but does not reach a solution inside the budget. LaCAM\textsuperscript{*}-PC uses roughly twice the median memory of LaCAM-PC and nearly twice its peak, the cost of retaining the discovered graph.

\subsection{Precedence-Donation Ablation Details}
\label{app:donation-results}

The ablation in Figure~5 of the main paper uses 100 instances from the precedence-structure suite (Appendix~\ref{app:benchmark-structure}). They comprise five base instances on each of its four maps, each in all five dependency families, with loads split evenly between medium and high and goal counts split evenly between four and eight per agent. Beyond the coverage effect reported in the main paper, two further observations follow from the same ablation. On the 25\% of instances that PIBT-PC fails in both settings, disabling donation reduces completed progress on every pair, with a median deficit of 894 events, so donation advances the dependency graph even where it does not change the final classification. For the LaCAM variants, which solve every instance either way, disabling donation yields lower final loss on 69\% and 70\% of the common successes. Precedence donation therefore changes the search trajectory rather than guaranteeing better bounded-time quality once systematic enumeration is available. A separate paired rerun on the same instances shows that donation also costs the LaCAM variants little search effort, as disabling it lowers their geometric-mean first-solution time, high-level expansions, and constraint-tree nodes by only 3 to 5\% on the instances both settings solve.

\subsection{Convergence Toward Known Optima}
\label{app:optimality-convergence}

CBS-PC returns an optimal sum-of-loss solution on the 130 standard-scale instances it solves, so the paired excess reported in the main paper is an excess over the true optimum on those instances. We rerun LaCAM\textsuperscript{*}-PC for 300 seconds on the same 130 instances.

\begin{table}[t]
\centering
\caption{Cumulative LaCAM\textsuperscript{*}-PC matches to the CBS-PC optimum.}
\label{tab:appendix-optimum-matches}
    \begin{tabular}{@{}lrr@{}}
    \toprule
    Time & Matches & Fraction \\
    \midrule
    30 s  & 37/130 & 28.46\% \\
    60 s  & 40/130 & 30.77\% \\
    120 s & 41/130 & 31.54\% \\
    180 s & 44/130 & 33.85\% \\
    300 s & 44/130 & 33.85\% \\
    \bottomrule
    \end{tabular}
\end{table}

LaCAM\textsuperscript{*}-PC reaches the known optimum on 44 instances (Table~\ref{tab:appendix-optimum-matches}), and its geometric-mean excess over the optimum falls from 1.1\% at 30 seconds to 0.8\% at 300 seconds. One run exhausts its search and certifies optimality after 21.14 seconds, while the other 129 terminate at the 300-second limit with checked incumbents. These results give empirical evidence of convergence toward the optimum.

Beyond these 130 instances, the root value of the admissible STN bound (Appendix~\ref{app:heuristic-proofs}) bounds the optimum of every instance. Over the 4,603 standard instances that LaCAM\textsuperscript{*}-PC solves within 30 seconds, its median solution lies 2.5\% above this bound, ranging from 0.2\% at $\rho = 1$ to 7\% at $\rho = 0$ on the broader conditions and reaching 15\% on the precedence-structure suite. Sixty of its solutions match the bound and are therefore provably optimal.

\subsection{Residual-STN Ablation}
\label{app:stn-results}

Coverage is effectively identical under the two bounds, and on common successes the final loss is unchanged on the large majority of instances, with the remainder split almost evenly between the two. The tighter bound therefore does not consistently improve bounded-time solution quality. It does change the search effort. Summed over all paired runs, generated successors and low-level nodes both fall by roughly a tenth, at an evaluation overhead of under three percent. The per-run mean is near zero, since the reduction is concentrated on the runs expanding the most nodes.

Figure~\ref{fig:stn-family} separates these effects by precedence structure, averaging the paired change over instances within each family. Most families show changes whose confidence intervals include zero. The exceptions include serial critical chains, where the STN bound increases both generated successors and low-level nodes. A plausible explanation is that a chain propagates delay along its full length, so states deep in the chain receive large heuristic values and are pruned. Depth-first exploration prefers those descents, so pruning them forces backtracking into breadth that a LIFO scheduler would otherwise never visit. Hence, the bound is behaving correctly but the scheduler is not equipped to convert it into fewer expansions on that structure. Pairing the bound with a scheduler that orders expansions by $f$ rather than by depth is a potential direction for recovering the same reduction there.

The residual network therefore provides cheaper incumbent pruning at low evaluation cost across the benchmark, with the serial-chain case marking where the current LIFO frontier limits what a stronger bound can deliver.

\subsection{Baselines at 300 Seconds}
\label{app:baselines-300s}

To test whether the 30-second limit disadvantages the baselines, we rerun CBS-PC and PBS-PC with a 300-second limit, which is ten times our budget and the limit of the original MAPF-PC evaluation, on a stratified sample of the 5,020 standard instances that covers every benchmark setting and contains 550 instances, about 11\% of the total. The reruns use the same binaries and the same 12~GiB memory limit on a second machine. Table~\ref{tab:appendix-baselines-300s} compares them with our methods at 30 seconds on the same sample.

\begin{table}[t]
\centering
\small
\setlength{\tabcolsep}{4pt}
\caption{Success rates (\%) on the 550-instance sample by benchmark suite. Baselines at 30 and 300 seconds, our methods at 30 seconds.}
\label{tab:appendix-baselines-300s}
\begin{tabular}{@{}llrrrr@{}}
\toprule
Method & Limit & Sweeps & Cross-map & Structure & All \\
 & & (130) & (324) & (96) & (550) \\
\midrule
CBS-PC & 30 s & 0.0 & 4.3 & 0.0 & 2.5 \\
CBS-PC & 300 s & 0.0 & 11.4 & 0.0 & 6.7 \\
PBS-PC & 30 s & 10.8 & 35.5 & 0.0 & 23.5 \\
PBS-PC & 300 s & 41.5 & 44.1 & 3.1 & 36.4 \\
\midrule
PIBT-PC & 30 s & 60.0 & 71.9 & 75.0 & 69.6 \\
LaCAM-PC & 30 s & 100.0 & 84.6 & 89.6 & 89.1 \\
LaCAM\textsuperscript{*}-PC & 30 s & 100.0 & 87.3 & 95.8 & 91.8 \\
\bottomrule
\end{tabular}
\end{table}

At 300 seconds, CBS-PC solves 37 instances and PBS-PC 200, against 505 for LaCAM\textsuperscript{*}-PC at 30 seconds. CBS-PC ends 470 runs at the time limit and 42 at the memory limit, and one run crashes. PBS-PC ends 329 runs at the time limit and reports no solution on 21. Every instance that a baseline solves in the main 30-second campaign is also solved at 300 seconds. Both LaCAM variants solve, within 30 seconds, every instance that either baseline solves at 300 seconds, as well as all 21 on which PBS-PC reports no solution. On the instances that both solve, the sum of loss of LaCAM-PC and LaCAM\textsuperscript{*}-PC lies within 1.4\% and 1.2\% of the CBS-PC optimum, and within 1.5\% and 1.8\% of PBS-PC.

\section{Supplementary Artifacts}
\label{app:supplementary-artifacts}

The code and benchmark are available at \url{https://github.com/virajparimi/scalable-mapf-pc}. The repository contains PIBT-PC, LaCAM-PC, and LaCAM\textsuperscript{*}-PC, our sum-of-loss adaptations of CBS-PC and PBS-PC (Appendix~\ref{app:baseline-adaptation}), and the 5,200 benchmark instances with their maps and an instance index, together with build instructions and scripts to run the benchmark. The project page at \url{https://scalable-mapf-pc-mers.csail.mit.edu} links the paper, the code, and a video of representative runs.

\end{document}